\documentclass[a4paper,12pt,reqno]{article}

\usepackage[margin=2cm]{geometry}
\usepackage{amsmath,amsthm,amssymb,stmaryrd}
\usepackage{cite}
\usepackage{enumitem}
\usepackage{booktabs,multirow}
\usepackage{graphicx}
\usepackage[hidelinks]{hyperref}

\theoremstyle{definition}
\newtheorem{theorem}{Theorem}[section]
\newtheorem{corollary}[theorem]{Corollary}
\newtheorem{lemma}[theorem]{Lemma}
\newtheorem{definition}[theorem]{Definition}

\newcommand{\F}{\mathbb{F}}
\newcommand{\cC}{\mathcal{C}}
\newcommand{\cI}{\mathcal{I}}
\newcommand{\cN}{\mathcal{N}}
\newcommand{\cQ}{\mathcal{Q}}
\newcommand{\cW}{\mathcal{W}}
\newcommand{\dsb}[1]{\llbracket #1\rrbracket}
\newcommand{\bc}{\mathbf{c}}
\newcommand{\bd}{\mathbf{d}}
\newcommand{\bh}{\mathbf{h}}
\newcommand{\bu}{\mathbf{u}}
\newcommand{\bv}{\mathbf{v}}
\newcommand{\bx}{\mathbf{x}}
\newcommand{\zero}{\mathbf{0}}
\newcommand{\bO}{\mathbf{O}}
\newcommand{\bgamma}{\boldsymbol{\gamma}}
\newcommand{\bH}{\mathbf{H}}
\DeclareMathOperator{\wt}{wt}
\DeclareMathOperator{\Tr}{Tr}
\DeclareMathOperator{\supp}{supp}

\title{\textbf{Improved Quantum Stabilizer Codes From Bivariate Polynomials and Trace Maps}}
\author{
  Yang Li\thanks{School of Physical and Mathematical Sciences, Nanyang Technological University, 21 Nanyang Link, Singapore 637371, Singapore. Email: yanglimath@163.com.},~
  San Ling\thanks{School of Physical and Mathematical Sciences, Nanyang Technological University, 21 Nanyang Link, Singapore 637371, Singapore. VinUniversity, Vinhomes Ocean Park, Gia Lam, Hanoi 100000, Vietnam. Email: lingsan@ntu.edu.sg, ling.s@vinuni.edu.vn.},~
  Runqing Qiu\thanks{School of Mathematics, Hefei University of Technology, Hefei, Anhui 230601, China. Email: runqingqiumath@163.com.},~
  Zhonghua Sun\thanks{School of Mathematics, Hefei University of Technology, Hefei, Anhui 230601, China. Email: sunzhonghuas@163.com.}
}
\date{}

\begin{document}
\maketitle

\begin{abstract}
  Let $q\geq 3$ be a prime power
  and let $m\geq 1$ be an integer.
  In this paper, we construct matrices
  over $\F_{q^2}$ with $7m+1$ rows from bivariate polynomials over $\F_{q^{2m}}$
  and the trace map to $\F_{q^2}$,
  such that their row spaces are Hermitian self-orthogonal linear codes
  and every five columns are linearly independent.
  Via the Hermitian construction,
  these matrices yield pure $\dsb{n,n-16,6}_q$ quantum stabilizer codes
  for an explicit set of lengths $n\leq q^4$ containing $q^4$
  when $m=1$ and pure $\dsb{nq^{4(m-1)},nq^{4(m-1)}-14m-2,6}_q$ stabilizer codes
  for every integer $24\leq n\leq q^4$ when $m\geq 2$.
  Moreover, when $m=1$, 
  we use the quantum linear programming bound to show 
  that the resulting $\dsb{n,n-16,6}_q$ stabilizer codes are distance-optimal among
  all $q$-ary quantum codes whenever $\sum_{s=0}^{3}\binom{n}{s}(q^2-1)^s>q^{16}$, in particular for $n=q^4$.
  For $q\in\{3,4\}$ and $m=1$, our stabilizer codes
  and those derived from them by lengthening directly yield $102$ new stabilizer codes
  with strictly larger minimum distances than the best known quantum codes
  of the same lengths and dimensions in Grassl's tables.
\end{abstract}



\section{Introduction}

For an integer $q\geq 2$, a $q$-ary \emph{quantum code}
with parameters $((n,K,\delta))_q$ is a $K$-dimensional subspace of $(\mathbb{C}^q)^{\otimes n}$
with minimum distance $\delta$, and it is called \emph{distance-optimal}
if no $((n,K,\delta'))_q$ quantum code with $\delta'>\delta$ exists.
For a prime power $q\geq 2$, a $q$-ary \emph{quantum stabilizer code}
with parameters $\dsb{n,\kappa,\delta}_q$ encodes $\kappa$ logical qudits
into $n$ physical qudits and has minimum distance $\delta$.
For brevity, we refer to quantum stabilizer codes simply
as stabilizer codes hereafter.
In particular, an $\dsb{n,\kappa,\delta}_q$ stabilizer code is an $((n,q^\kappa,\delta))_q$
quantum code whose \emph{dimension} as a stabilizer code is $\kappa$~\cite{AK}.
Such a stabilizer code can correct
up to $\lfloor(\delta-1)/2\rfloor$ qudit errors~\cite{Ketkar} or up to $\delta-1$ erasures~\cite{GrasslProp}.
It is called \emph{pure} if its stabilizer contains
no nonscalar error of weight less than $\delta$.

There are close connections between stabilizer codes
and classical linear codes over finite fields,
such as the CSS and Hermitian constructions~\cite{Ketkar}.
In general, the Hermitian construction
is believed to be more efficient than the CSS construction,
since it derives stabilizer codes over $\F_{q}$
from classical linear codes over $\F_{q^2}$ and this allows one
to design good candidate classical codes over a larger field.
Specifically, the Hermitian construction gives a pure $\dsb{n,n-2k,\delta}_q$ stabilizer code
from a $k\times n$ parity-check matrix $\bH$
over $\F_{q^2}$ of rank $k<n/2$ whose row space $\cC$ lies
in its Hermitian dual $\cC^{\perp_{\rm H}}$ and satisfies $d(\cC)>\delta=d(\cC^{\perp_{\rm H}})$,
where $d(\cdot)$ denotes the minimum Hamming distance.
Note also that $\delta=d(\cC^{\perp_{\rm H}})$ means
that every $\delta-1$ columns of $\bH$ are linearly independent
over $\F_{q^2}$ while some $\delta$ columns are linearly dependent.
It is well known
that quantum maximum distance separable (MDS) codes constructed
from classical MDS codes attain the quantum Singleton bound
with $k=\delta-1$ for lengths up to $q^2+1$,
and $q^2+2$ in special cases~\cite{GR2015,Rains}.
However, Ketkar \emph{et~al.} proved
that every $q$-ary MDS stabilizer code
with $\delta\geq 3$ has length at most $2q^2-2$ in~\cite[Theorem~63]{Ketkar}.
\emph{It is therefore of particular interest to construct stabilizer codes
with unbounded lengths for given $q$ and $\delta$.}

\subsection{Our motivations for studying stabilizer codes with unbounded lengths and minimum distance $6$}

In this work, we focus on $q$-ary stabilizer codes
with unbounded lengths and minimum distance $6$.
Recall that the minimum distance $\delta=6$ is the smallest distance
such that a quantum code corrects any two qudit errors
while simultaneously detecting a third,
or corrects up to five erasures~\cite{GrasslProp,Ketkar}.
For unbounded lengths over $\F_q$ with $q\geq 3$,
known explicit infinite families of stabilizer codes
with $\delta\geq 6$ come primarily from primitive narrow-sense Hermitian
Bose-Chaudhuri-Hocquenghem (BCH) codes and their extensions~\cite{Aly,Ketkar},
nonprimitive cyclic BCH codes~\cite{Aly,LaGuardia14},
constacyclic BCH codes~\cite{LWKL25,WZ26,ZLWY21},
and quantum Reed-Muller codes~\cite{SK2005}.
However, the direct BCH and constacyclic BCH constructions
apply only to sparse lengths of the form $q^{2s}-1$ or $q^{2s}$,
or to lengths satisfying specific divisibility conditions,
and their numbers of parity-check rows are determined by unions of
cyclotomic cosets over the underlying fields.
For quantum Reed-Muller codes of a fixed order,
the number of parity-check rows grows polynomially in the number of variables.

On the other hand,
the distribution of parameters in Grassl's tables
of quantum stabilizer codes~\cite{GrasslQuantum} further highlights the role of $\delta=6$.
These tables cover lengths $n\leq 256$ for $q=2$
and $n\leq 100$ for $q\in\{3,4,5,7,8\}$.
In these tables, the lower bound
for each entry is guaranteed by a known construction,
while the upper bound is obtained from theoretical bounds
that need not be tight for specific parameters.
Nevertheless, when many entries remain open
with wide gaps between the lower and upper bounds,
it is worthwhile to seek systematic explicit constructions
that raise the lower bounds.
We inspect all six alphabets in~\cite{GrasslQuantum}
beyond the quantum MDS length range $n\leq q^2+1$.
More than $98\%$ of the entries
with lower bound $2$ are closed for every alphabet.
For lower bound $3$,
more than $52\%$ of the entries are closed,
and this proportion exceeds $66\%$ for every nonbinary alphabet.
For lower bound $4$,
more than $33\%$ of the entries are still closed.
By contrast, at lower bound $5$,
the closed proportion drops sharply below $15\%$
across all six alphabets and even below $4\%$ for $q\in\{2,4,7,8\}$.
Moreover, wide gaps of at least $2$ between the lower
and upper bounds rise sharply at lower bound $5$
for every $q\geq 3$.
Based on computer search, the recent work~\cite{LYLFG26} improved three entries
in this range, namely $\dsb{80,63,6}_3$, $\dsb{80,64,6}_3$, and $\dsb{81,64,6}_3$.
In classical linear coding theory, appending an overall parity check
often raises the minimum distance from $5$ to $6$.
In the Hermitian construction, however, appending an overall parity check
does not in general preserve Hermitian self-orthogonality,
which makes raising the minimum distance of a quantum code
from $5$ to $6$ far less direct.
In this sense, constructing
explicit infinite families of stabilizer codes of minimum distance $6$
with unbounded lengths is a natural systematic target
for improving the best known stabilizer codes in~\cite{GrasslQuantum}.

\subsection{Our techniques and contributions}

In this paper,
for a prime power $q\geq 3$ and an integer $m\geq 1$,
we construct parity-check matrices over $\F_{q^2}$ with $7m+1$ rows whose
columns are indexed by points of a subset of $\F_{q^{2m}}^2$
and scaled by nonzero elements of $\F_{q^2}$.
Specifically, we start with the six monomials $1,x,y,x^2,xy,y^2$
and two homogeneous polynomials of degrees $3$
and $4$ over $\F_{q^{2m}}$ that vanish only at $(0,0)$.
The constant polynomial $1$ supplies one row,
while applying the trace map
from $\F_{q^{2m}}$ to $\F_{q^2}$ against an $\F_{q^2}$-basis of $\F_{q^{2m}}$
to each of the seven nonconstant polynomials contributes $m$ rows.
Evaluating these eight polynomials at any
five distinct points of $\F_{q^{2m}}^2$ yields five $\F_{q^{2m}}$-linearly independent vectors.
Together with the surjectivity of the trace map,
this ensures that every five columns
of the resulting matrix are linearly independent over $\F_{q^2}$.
We then choose the point set to be a union
of cosets of $\cW^2$ in $\F_{q^{2m}}^2$ indexed by a subset of $\F_{q^2}^2$,
where $\cW$ is the kernel of the trace map
from $\F_{q^{2m}}$ to $\F_{q^2}$.
Whenever this subset of $\F_{q^2}^2$
contains at least six points
on each of at least four lines of the form
$x=x_0$ in $\F_{q^2}^2$, the row space of this parity-check
matrix has minimum distance at least $8$
and its Hermitian dual has minimum distance $6$.
When $m\geq 2$, power sums over the cosets of $\cW^2$
make the row space Hermitian self-orthogonal for a suitable column scaling and every
such subset of $\F_{q^2}^2$ of size between $24$ and $q^4$.
When $m=1$, Hermitian self-orthogonality reduces to an orthogonality condition
on an $\F_q$-valued function on $\F_{q^2}^2$,
and we satisfy this condition explicitly
for all sizes in the set $\cI_q$ defined below.

For each prime power $q\geq 3$,
let $\cI_q$ be the set of integers
$n$ satisfying one of the following conditions.
\begin{enumerate}[label=\textup{(\roman*)},leftmargin=2em]
  \item $r(q^2-\max\{q-5,0\})\leq n\leq rq^2$ for some integer $4\leq r\leq q^2$.

  \item $q=3$ and $73\leq n\leq 80$.

  \item $q=4$ and $52\leq n\leq 251$.
\end{enumerate}
In particular, $\cI_q\subseteq\{24,25,\ldots,q^4\}$ contains all multiples $rq^2$ with $4\leq r\leq q^2$,
and we have
\begin{gather*}
  \cI_3=\{36,45,54,63\}\cup\{72,73,\ldots,81\},\ 
  \cI_4=\{52,53,\ldots,251\}\cup\{256\}, ~
  \text{and }\cI_5=\{25r:\,4\leq r\leq 25\}.
\end{gather*}

These explicit constructions yield the following main result.

\begin{theorem}\label{thm:main}
  Let $q\geq 3$ be a prime power
  and let $m\geq 1$ be an integer.
  Then there exists an explicit pure stabilizer code with parameters
  $$
    \dsb{\,nq^{4(m-1)},\,nq^{4(m-1)}-14m-2,\,6\,}_q
  $$
  for every $n\in\cI_q$ when $m=1$,
  and for every integer $24\leq n\leq q^4$ when $m\geq 2$.
\end{theorem}

We also establish the distance-optimality
of the $m=1$ stabilizer codes $\dsb{n,n-16,6}_q$ from Theorem~\ref{thm:main}.

\begin{corollary}\label{cor:optimal}
  Let $q\geq 3$ be a prime power and let $n\in\cI_q$ satisfy
  \begin{equation}\label{eq:opt-cond}
    \sum_{s=0}^{3}\binom{n}{s}(q^2-1)^s>q^{16}.
  \end{equation}
  Then no $((n,q^{n-16},\delta))_q$ quantum code with $\delta\geq 7$ exists,
  and the pure $\dsb{n,n-16,6}_q$ stabilizer code from Theorem~\ref{thm:main}
  with $m=1$ is distance-optimal among all $q$-ary quantum codes.
  In particular,~\eqref{eq:opt-cond} holds for $n=q^4\in\cI_q$ for every prime power $q\geq 3$.
\end{corollary}

For $q\in\{3,4,5\}$, condition~\eqref{eq:opt-cond} holds in $\cI_q$
for $n=81$ when $q=3$,
for $n\in\{198,199,\ldots,251\}\cup\{256\}$ when $q=4$,
and for $n\in\{25r:\,17\leq r\leq 25\}$ when $q=5$.
In particular, condition~(iii) in the definition of $\cI_q$
yields $51$ distance-optimal $4$-ary stabilizer codes
whose lengths are not multiples of $16$.
In addition, a detailed comparison in Section~\ref{sec:tables} shows
that at length $q^{4m}$ with $m\geq 1$,
the pure $\dsb{q^{4m},q^{4m}-14m-2,6}_q$ stabilizer codes from Theorem~\ref{thm:main}
have larger dimensions than the quantum BCH codes~\cite{Ketkar}
and quantum Reed-Muller codes~\cite{SK2005} of minimum distance at least $6$.
Moreover, compared with Grassl's tables~\cite{GrasslQuantum} at the same length
and dimension for $q\in\{3,4\}$, our construction yields $102$ stabilizer codes
with strictly larger minimum distances.
Specifically, $49$ of them come directly from the infinite family
in Theorem~\ref{thm:main}, while $53$ are obtained by lengthening.
All these $102$ stabilizer codes are obtained explicitly
without any computer search.

\subsection{Organization of the paper}

The rest of the paper is organized as follows.
Section~\ref{sec:prelim} recalls preliminary results on linear and quantum codes.
Section~\ref{sec:constr} constructs our parity-check matrices from bivariate polynomials
and trace maps, establishes Hermitian self-orthogonality for their row spaces,
and proves Theorem~\ref{thm:main} and Corollary~\ref{cor:optimal}.
Section~\ref{sec:tables} compares our stabilizer codes with known infinite families
and with the known constructions in Grassl's tables.
Finally, Section~\ref{sec:concl} concludes the paper.

\section{Preliminaries}\label{sec:prelim}

In this section, we fix notation
and recall known results on linear and quantum codes.
Let $q$ be a prime power.
We write $\F_q^*=\F_q\setminus\{0\}$ and let $\zero$
and $\bO$ denote the zero vector
and the zero matrix of the appropriate sizes.
For a vector $\bc=(c_1,\ldots,c_n)\in\F_q^n$,
its \emph{support} is $\supp(\bc)=\{1\leq i\leq n:\,c_i\ne 0\}$ and its \emph{Hamming weight} is $\wt(\bc)=|\supp(\bc)|$.
For a function $w:S\to\F_q$ on a set $S$,
we write $\supp(w)=\{P\in S:\,w(P)\ne 0\}$.
For an integer $s\geq 0$,
we write $\F_q[z]_{\leq s}$ for the space of polynomials
in $\F_q[z]$ of degree at most $s$.
When $s\geq 1$, the trace map $\Tr_{\F_{q^s}/\F_q}:\F_{q^s}\to\F_q$ is given by $\Tr_{\F_{q^s}/\F_q}(z)=\sum_{i=0}^{s-1}z^{q^i}$
and is surjective onto $\F_q$.
Given a subset $U$ of an $\F_q$-vector space $V$,
we write $\operatorname{span}_{\F_q}(U)$ for the $\F_q$-linear span of $U$
and we call $U$ a \emph{spanning set} of $V$
if $\operatorname{span}_{\F_q}(U)=V$.
A subspace $\cC$ of $\F_q^n$ of dimension $k=\dim_{\F_q}(\cC)$
with $1\leq k<n$ is called an $[n,k]_q$ \emph{linear code}.
Its minimum distance is $d(\cC)=\min\{\wt(\bc):\,\bc\in\cC\setminus\{\zero\}\}$,
and $\cC$ is called an $[n,k,d]_q$ linear code if $d(\cC)=d$.

The \emph{Hermitian dual} of a linear code
$\cC\subseteq\F_{q^2}^n$ is defined as
$$
  \cC^{\perp_{\rm H}}=\Bigl\{\bx=(x_1,\ldots,x_n)\in\F_{q^2}^{n}:\,\sum_{i=1}^{n} x_i c_i^q=0\text{ for all }\bc=(c_1,\ldots,c_n)\in\cC\Bigr\}.
$$
We call $\cC$ \emph{Hermitian self-orthogonal} if $\cC\subseteq\cC^{\perp_{\rm H}}$.
For a matrix $\bH\in\F_{q^2}^{k\times n}$ with row space $\cC$,
let $\bH^\dagger$ be the transpose of the matrix obtained
from $\bH$ by raising every entry to its $q$th power.
It is clear that $\cC$ is Hermitian self-orthogonal
if and only if $\bH\bH^\dagger=\bO$.
Moreover, a vector $\bx=(x_1,\ldots,x_n)\in\F_{q^2}^n$ lies in $\cC^{\perp_{\rm H}}$
if and only if $\bH(x_1^q,\ldots,x_n^q)^{\mathsf{T}}=\zero$.
Since raising every entry to its $q$th power preserves
Hamming weight, when $\bH$ has rank less than $n$,
the minimum distance $d(\cC^{\perp_{\rm H}})$
equals the smallest number of $\F_{q^2}$-linearly dependent columns of $\bH$.
The following lemma gives the Hermitian construction of stabilizer codes.

\begin{lemma}[{\cite[Corollary~19]{Ketkar}}]\label{lem:hermitian}
  Let $q\geq 2$ be a prime power and let $\cC\subseteq\F_{q^2}^n$
  be an $[n,k]_{q^2}$ linear code satisfying $\cC\subseteq\cC^{\perp_{\rm H}}$ and $1\leq k<n/2$.
  Then there exists a stabilizer code $\cQ$ with parameters
  $$
    \dsb{\,n,\,n-2k,\,\delta=\min\{\wt(\bx):\,\bx\in\cC^{\perp_{\rm H}}\setminus\cC\}\,}_q.
  $$
  If $d(\cC)>d(\cC^{\perp_{\rm H}})$, then $\cQ$ is pure and $\delta=d(\cC^{\perp_{\rm H}})$.
\end{lemma}

The following propagation rule can be directly
used to derive more stabilizer codes from known ones.

\begin{lemma}[{\cite[Lemma~69]{Ketkar}}]\label{lem:lengthen}
  Let $q\geq 2$ be a prime power and let $\cQ$
  be an $\dsb{n,\kappa,\delta}_q$ stabilizer code with $\kappa\geq 1$ and $\delta\geq 2$.
  Then for every integer $a\geq 1$,
  lengthening $\cQ$ by $a$ coordinates yields an $\dsb{n+a,\kappa,\delta}_q$ stabilizer code.
\end{lemma}

For integers $q\geq 2$, $n\geq 1$, and $0\leq j\leq n$,
the $q^2$-ary \emph{Krawtchouk polynomial} of degree $j$ is defined by
\begin{equation}\label{eq:K}
  K_j(x)=\sum_{s=0}^{j}(-1)^s(q^2-1)^{j-s}\binom{x}{s}\binom{n-x}{j-s},
\end{equation}  
with the convention that $\binom{a}{b}=0$ for integers $a\geq 0$
whenever $b<0$ or $b>a$.

\begin{lemma}[{\cite[Proof of Corollary~29]{Ketkar}}]\label{lem:inter}
  Let $q\geq 2$ be a prime power
  and let $n\geq 1$ be an integer.
  Then for all integers $0\leq r,s\leq n$
  and every vector $\bv\in\F_{q^2}^n$ of weight $\wt(\bv)=t$, we have
  $$
    \bigl|\{\bu\in\F_{q^2}^n:\,\wt(\bu)=r,\,\wt(\bu-\bv)=s\}\bigr|
    =q^{-2n}\sum_{i=0}^{n}K_r(i)K_s(i)K_i(t).
  $$
\end{lemma}

The following lemma restates the quantum linear programming bound
for arbitrary $q$-ary quantum codes.

\begin{lemma}[{\cite[Theorem~1]{LX2010}}]\label{lem:lp-bound}
  Let $\cQ$ be an $((n,K,\delta))_q$ quantum code with $K>1$
  and $q\geq 2$, and let $0\in S\subseteq\{0,1,\ldots,\delta-1\}$.
  Let $f(x)=\sum_{i=0}^{n}f_i K_i(x)$ be a polynomial
  with real coefficients $f_0,\ldots,f_n$ satisfying the following conditions.
  \begin{enumerate}[label=\textup{\arabic*)},leftmargin=2em]
    \item We have $f_x>0$ for all $x\in S$
      and $f_i\geq 0$ for all $0\leq i\leq n$.

    \item We have $f(x)\leq 0$ for all $x\in\{0,1,\ldots,n\}\setminus S$.
  \end{enumerate}
  Then 
  $$K\leq\frac{1}{q^n}\max\left\{\frac{f(x)}{f_x}:\,x\in S\right\}.$$
\end{lemma}

At the end of this section,
we recall a result on power sums over finite fields.

\begin{lemma}[{\cite[Lemma~6.3]{LN1997}}]\label{lem:powersum}
  Let $q$ be a prime power
  and let $e\geq 0$ be an integer.
  With the convention $0^0=1$, we have
  $$
    \sum_{v\in\F_q} v^e=\begin{cases}
      -1, & \text{if }e>0\text{ and }(q-1)\mid e,\\
      0, & \text{otherwise.}
    \end{cases}
  $$
\end{lemma}

\section{Pure stabilizer codes from bivariate polynomials}\label{sec:constr}

In this section, we first establish the linear independence
of every five columns of our parity-check matrices
and Hermitian self-orthogonality for their row spaces.
We then construct explicit $\F_q$-valued functions for $m=1$
and prove Theorem~\ref{thm:main} and Corollary~\ref{cor:optimal}.

\subsection{Parity-check matrices from bivariate polynomials}\label{subsec:parity-check}

We begin by defining the parity-check matrices $\bH_m(X,\bgamma)$
over $\F_{q^2}$ with $7m+1$ rows
from bivariate polynomials over $\F_{q^{2m}}$ evaluated on subsets $X\subseteq\F_{q^{2m}}^2$.
Let $q\geq 3$ be a prime power
and let $m\geq 1$ be an integer.
We consider polynomials $\cN_3,\cN_4\in\F_{q^{2m}}[x,y]$ satisfying, for $j\in\{3,4\}$,
\begin{equation}\label{eq:homog}
  \begin{aligned}
    \cN_j\text{ is homogeneous of degree }j,\text{ with }\cN_j(0,1)=1~
    \text{and }\cN_j(x,y)\ne 0\text{ for }(x,y)\in\F_{q^{2m}}^2\setminus\{(0,0)\}.
  \end{aligned}
\end{equation}
For $j\in\{3,4\}$,
let $g_j(z)=z^j+\sum_{s=0}^{j-1}g_{j,s}z^s\in\F_{q^{2m}}[z]$ be a monic irreducible polynomial of degree $j$.
Then the polynomial $y^j+\sum_{s=0}^{j-1}g_{j,s}x^{j-s}y^s$ is homogeneous of degree $j$,
takes the value $1$ at $(0,1)$, and equals $x^jg_j(y/x)$ for $x\ne 0$,
which shows that it does not vanish at any $(x,y)\ne(0,0)$.
Hence, polynomials satisfying~\eqref{eq:homog} exist for every prime power $q$
and every integer $m\geq 1$.

\begin{definition}\label{def:check-matrix}
  Let $q\geq 3$ be a prime power,
  let $m\geq 1$ be an integer,
  and let $\cN_3,\cN_4\in\F_{q^{2m}}[x,y]$ satisfy~\eqref{eq:homog}.
  Order the eight polynomials $f_0,f_1,\ldots,f_7\in\F_{q^{2m}}[x,y]$ as
  \begin{align*}
    f_0(x,y)&=1,\ f_1(x,y)=x,\ f_2(x,y)=y,\ f_3(x,y)=x^2,\\
    f_4(x,y)&=xy,\ f_5(x,y)=y^2,\ f_6(x,y)=\cN_3(x,y),\ f_7(x,y)=\cN_4(x,y).
  \end{align*}
  Fix an $\F_{q^2}$-basis $\beta_1,\ldots,\beta_m$ of $\F_{q^{2m}}$ with $\beta_1=1$ when $m=1$.
  Given a point $P=(x,y)\in\F_{q^{2m}}^2$, we write the column vector
  $$
    \bh_m(P)=\bigl(1,\bigl(\Tr_{\F_{q^{2m}}/\F_{q^2}}(\beta_i f_1(P))\bigr)_{1\leq i\leq m},\ldots,\bigl(\Tr_{\F_{q^{2m}}/\F_{q^2}}(\beta_i f_7(P))\bigr)_{1\leq i\leq m}\bigr)^{\mathsf{T}}\in\F_{q^2}^{7m+1}.
  $$
  For a nonempty subset $X\subseteq\F_{q^{2m}}^2$ and a vector $\bgamma=(\gamma_P)_{P\in X}\in(\F_{q^2}^*)^X$,
  define the parity-check matrix
  $$
    \bH_m(X,\bgamma)=\bigl(\gamma_P\,\bh_m(P)\bigr)_{P\in X}\in\F_{q^2}^{(7m+1)\times|X|},
  $$
  and denote by $\cC_m(X,\bgamma)\subseteq\F_{q^2}^{|X|}$ its row space over $\F_{q^2}$.
\end{definition}

When $m=1$, the column vector in Definition~\ref{def:check-matrix} is $\bh_1(P)=(f_0(P),\ldots,f_7(P))^{\mathsf{T}}$.
The choice of $f_0,\ldots,f_7$ in Definition~\ref{def:check-matrix} is motivated
by the geometry of five points in $\F_{q^{2m}}^2$.
In fact, the six monomials $1,x,y,x^2,xy,y^2$
separate any five points of which no four are collinear~\cite{Couvreur},
whereas on every affine line $P_0+z\bd$ with $P_0\in\F_{q^{2m}}^2$ and $\bd\in\F_{q^{2m}}^2\setminus\{\zero\}$,
adjoining $\cN_3$ and $\cN_4$
extends $f_0(P_0+z\bd),\ldots,f_5(P_0+z\bd)$ to a spanning set of $\F_{q^{2m}}[z]_{\leq 4}$.
Unlike Dumer's classical construction~\cite{Dumer1995}, 
combining these bivariate polynomials with trace maps and $(X,\bgamma)$ 
achieves Hermitian self-orthogonality at flexible lengths and yields 
pure stabilizer codes of minimum distance $6$, 
including distance-optimal families and improved ones. 
In the next lemma, we show
that every five columns of $\bH_m(X,\bgamma)$ are linearly independent,
while six columns indexed
by points on a suitable line are linearly dependent.

\begin{lemma}\label{lem:five-indep}
  Let $q\geq 3$ be a prime power,
  let $m\geq 1$ be an integer,
  and let $\cN_3,\cN_4\in\F_{q^{2m}}[x,y]$ satisfy~\eqref{eq:homog}.
  For a nonempty subset $X\subseteq\F_{q^{2m}}^2$ and a vector $\bgamma\in(\F_{q^2}^*)^X$,
  let $\bH_m(X,\bgamma)$ be as in Definition~\ref{def:check-matrix}.
  Then the following statements hold.
  \begin{enumerate}[label=\textup{\arabic*)},leftmargin=2em]
    \item If $|X|\geq 5$,
      then every five columns of $\bH_m(X,\bgamma)$ are $\F_{q^2}$-linearly independent.

    \item If $X$ contains six distinct points of the form $P_0+z\bd$
      with $P_0\in\F_{q^{2m}}^2$, $\bd\in\F_{q^{2m}}^2\setminus\{\zero\}$, and $z$ ranging
      over a subset of $\F_{q^2}$ of size $6$,
      then those six columns of $\bH_m(X,\bgamma)$ are $\F_{q^2}$-linearly dependent
      and $d\bigl(\cC_m(X,\bgamma)^{\perp_{\rm H}}\bigr)=6$.
  \end{enumerate}
\end{lemma}
\begin{proof}
  1) Since scaling columns by nonzero elements preserves $\F_{q^2}$-linear independence,
  we may assume $\gamma_P=1$ for all $P\in X$.
  Let $P_1,\ldots,P_5\in X$ be any five distinct points.

  We first show that
  if $c_1,\ldots,c_5\in\F_{q^{2m}}$ satisfy $\sum_{t=1}^5 c_t f_\ell(P_t)=0$ for all $0\leq\ell\leq 7$, then $c_1=\cdots=c_5=0$.
  Consider any affine line $P_0+z\bd$
  over $\F_{q^{2m}}$ with $P_0=(x_0,y_0)\in\F_{q^{2m}}^2$ and $\bd=(d_1,d_2)\in\F_{q^{2m}}^2\setminus\{\zero\}$.
  Since $(d_1,d_2)\ne(0,0)$, either $d_1\ne 0$, in which case $1$,
  $x_0+d_1z$, and $(x_0+d_1z)^2$ form a basis of $\F_{q^{2m}}[z]_{\leq 2}$,
  or $d_2\ne 0$, in which case $1$,
  $y_0+d_2z$, and $(y_0+d_2z)^2$ form a basis of $\F_{q^{2m}}[z]_{\leq 2}$.
  In either case,
  the six polynomials $f_0(P_0+z\bd),\ldots,f_5(P_0+z\bd)$ form a spanning set of $\F_{q^{2m}}[z]_{\leq 2}$,
  while $\cN_3(P_0+z\bd)$ and $\cN_4(P_0+z\bd)$ have leading terms $\cN_3(\bd)z^3$
  and $\cN_4(\bd)z^4$ with nonzero coefficients by~\eqref{eq:homog}.
  Thus, $f_0(P_0+z\bd),\ldots,f_6(P_0+z\bd)$ form a spanning set of $\F_{q^{2m}}[z]_{\leq 3}$,
  and $f_0(P_0+z\bd),\ldots,f_7(P_0+z\bd)$ form a spanning set of $\F_{q^{2m}}[z]_{\leq 4}$.
  We now distinguish three cases
  according to the maximum number of collinear points among $P_1,\ldots,P_5$.
  \begin{enumerate}[label=\emph{Case~\arabic*:},leftmargin=*]
    \item If all five points lie on one affine line $P_0+z\bd$,
      write $P_t=P_0+z_t\bd$ for $1\leq t\leq 5$, where $z_1,\ldots,z_5\in\F_{q^{2m}}$ are distinct.
      Since $f_0(P_0+z\bd),\ldots,f_7(P_0+z\bd)$ form a spanning set of $\F_{q^{2m}}[z]_{\leq 4}$, each monomial
      $z^j$ with $0\leq j\leq 4$ is an $\F_{q^{2m}}$-linear combination of them.
      The condition $\sum_{t=1}^5 c_t f_\ell(P_t)=0$ for all $0\leq\ell\leq 7$ therefore yields $\sum_{t=1}^5 c_t z_t^j=0$
      for all $0\leq j\leq 4$.
      As $z_1,\ldots,z_5$ are distinct,
      the $5\times 5$ Vandermonde matrix $(z_t^j)_{0\leq j\leq 4,\,1\leq t\leq 5}$ is nonsingular, which gives $c_1=\cdots=c_5=0$.

    \item If exactly four points lie on an affine line $\lambda(x,y)=0$,
      assume without loss of generality
      that $P_1,P_2,P_3,P_4$ lie on this line and $P_5$ does not.
      Since $\lambda\in\operatorname{span}_{\F_{q^{2m}}}\{f_0,f_1,f_2\}$, we have $\sum_{t=1}^5 c_t\lambda(P_t)=0$.
      As $\lambda(P_1)=\cdots=\lambda(P_4)=0$ and $\lambda(P_5)\ne 0$, it follows that $c_5=0$.
      Writing this line as $P_0+z\bd$
      and $P_t=P_0+z_t\bd$ for $1\leq t\leq 4$ with distinct $z_1,\ldots,z_4\in\F_{q^{2m}}$,
      we note that $f_0(P_0+z\bd),\ldots,f_6(P_0+z\bd)$ form a spanning set of $\F_{q^{2m}}[z]_{\leq 3}$.
      Hence, $\sum_{t=1}^4 c_t f_\ell(P_t)=0$ for all $0\leq\ell\leq 6$ implies $\sum_{t=1}^4 c_t z_t^j=0$ for all $0\leq j\leq 3$.
      Since $z_1,\ldots,z_4$ are distinct,
      the $4\times 4$ Vandermonde matrix $(z_t^j)_{0\leq j\leq 3,\,1\leq t\leq 4}$ is nonsingular, which gives $c_1=c_2=c_3=c_4=0$.

    \item If no four points are collinear, fix $t\in\{1,\ldots,5\}$.
      Note that each affine line through $P_t$
      contains at most two of the four points in $\{P_1,\ldots,P_5\}\setminus\{P_t\}$.
      If one such line contains two of them,
      we pair each of those two
      with one of the other two points, and otherwise
      take any partition of these four points into two pairs.
      In both cases, the two pairs determine affine lines $\lambda_1(x,y)=0$
      and $\lambda_2(x,y)=0$ not passing through $P_t$.
      Translating~\cite[Proposition~7.3]{Couvreur} into our notation,
      we immediately conclude that the quadratic polynomial $\lambda_1(x,y)\lambda_2(x,y)\in\operatorname{span}_{\F_{q^{2m}}}\{f_0,\ldots,f_5\}$ vanishes on $\{P_1,\ldots,P_5\}\setminus\{P_t\}$
      and is nonzero at $P_t$.
      From $\sum_{s=1}^5 c_s\lambda_1(P_s)\lambda_2(P_s)=0$, we obtain $c_t=0$.
      Since $t\in\{1,\ldots,5\}$ is arbitrary, $c_1=\cdots=c_5=0$.
  \end{enumerate}

  With the above argument, we next
  deduce the $\F_{q^2}$-linear independence of the five columns $\bh_m(P_1),\ldots,\bh_m(P_5)$.
  Let $c_1,\ldots,c_5\in\F_{q^2}$ satisfy $\sum_{t=1}^5 c_t\bh_m(P_t)=\zero$.
  Then the first row yields $\sum_{t=1}^5 c_t=0$,
  and for all indices $1\leq\ell\leq 7$ and $1\leq i\leq m$ we have
  $$
    \Tr_{\F_{q^{2m}}/\F_{q^2}}\!\left(\beta_i\sum_{t=1}^5 c_t f_\ell(P_t)\right)=\sum_{t=1}^5 c_t\Tr_{\F_{q^{2m}}/\F_{q^2}}\bigl(\beta_i f_\ell(P_t)\bigr)=0.
  $$
  Since $\beta_1,\ldots,\beta_m$ is an $\F_{q^2}$-basis of $\F_{q^{2m}}$
  and $\Tr_{\F_{q^{2m}}/\F_{q^2}}$ is $\F_{q^2}$-linear, the element $v\sum_{t=1}^5 c_t f_\ell(P_t)$ has trace $0$
  for every $v\in\F_{q^{2m}}$ and every $1\leq\ell\leq 7$.
  If $\sum_{t=1}^5 c_t f_\ell(P_t)\ne 0$ for some $\ell$, then these elements range
  over all of $\F_{q^{2m}}$ as $v$ varies,
  contrary to the surjectivity of $\Tr_{\F_{q^{2m}}/\F_{q^2}}$ onto $\F_{q^2}$.
  As a result, we have $\sum_{t=1}^5 c_t f_\ell(P_t)=0$ for all $0\leq\ell\leq 7$,
  and the first part of the proof gives $c_1=\cdots=c_5=0$.
  In other words, the five columns $\bh_m(P_1),\ldots,\bh_m(P_5)$ are $\F_{q^2}$-linearly independent.
  Since $P_1,\ldots,P_5\in X$ are chosen arbitrarily,
  every five columns of $\bH_m(X,\bgamma)$ are $\F_{q^2}$-linearly independent.

  2) Write the six given points as $P_t=P_0+z_t\bd$ for $1\leq t\leq 6$,
  where $z_1,\ldots,z_6\in\F_{q^2}$ are distinct.
  To show that the six columns of $\bH_m(X,\bgamma)$ indexed
  by $P_1,\ldots,P_6$ are $\F_{q^2}$-linearly dependent, note that for $z\in\F_{q^2}$,
  each $f_\ell(P_0+z\bd)$ with $0\leq\ell\leq 7$ is a polynomial in $z$
  of degree at most $4$ with coefficients in $\F_{q^{2m}}$.
  Since $z^j\in\F_{q^2}$ for $0\leq j\leq 4$ and $\Tr_{\F_{q^{2m}}/\F_{q^2}}$ is $\F_{q^2}$-linear,
  each entry of $\bh_m(P_0+z\bd)$
  is the value at $z$ of a polynomial in $\F_{q^2}[z]_{\leq 4}$.
  Hence, every row of the $(7m+1)\times 6$ matrix
  with columns $\bh_m(P_1),\ldots,\bh_m(P_6)$ lies in the image
  of the evaluation map from $\F_{q^2}[z]_{\leq 4}$ to $\F_{q^2}^6$ at $z_1,\ldots,z_6$.
  This image has dimension at most $5$ since $\dim_{\F_{q^2}}(\F_{q^2}[z]_{\leq 4})=5$.
  It follows that the six vectors $\bh_m(P_1),\ldots,\bh_m(P_6)$,
  as well as the corresponding six columns of $\bH_m(X,\bgamma)$ obtained
  by nonzero scaling, are $\F_{q^2}$-linearly dependent.
  Combining this with Lemma~\ref{lem:five-indep}.1) further yields $d\bigl(\cC_m(X,\bgamma)^{\perp_{\rm H}}\bigr)=6$.
\end{proof}

\subsection{Hermitian self-orthogonality on the sets $X_\Omega$}

We next construct subsets $X\subseteq\F_{q^{2m}}^2$ on
which the row space $\cC_m(X,\bgamma)$ is a Hermitian self-orthogonal linear code
for a suitable $\bgamma$.
For a prime power $q\geq 3$ and an integer $m\geq 1$,
since the $\F_{q^2}$-linear trace map $\Tr_{\F_{q^{2m}}/\F_{q^2}}:\F_{q^{2m}}\to\F_{q^2}$ is surjective,
its kernel $\cW\subseteq\F_{q^{2m}}$ has size $q^{2(m-1)}$
and we may fix $\theta\in\F_{q^{2m}}$ with $\Tr_{\F_{q^{2m}}/\F_{q^2}}(\theta)=1$.
  For a nonempty subset $\Omega\subseteq\F_{q^2}^2$, we consider the set 
  \begin{equation}\label{eq:X-Omega}
    X_\Omega=\theta\Omega+\cW^2=\bigl\{(\theta x+\xi_1,\theta y+\xi_2):\,(x,y)\in\Omega\text{ and }(\xi_1,\xi_2)\in\cW^2\bigr\}\subseteq\F_{q^{2m}}^2.    
  \end{equation}

By definition, the linear code $\cC_m(X_\Omega,\bgamma)$
is Hermitian self-orthogonal if and only if
$$
  \bH_m(X_\Omega,\bgamma)\bH_m(X_\Omega,\bgamma)^\dagger=\bO.
$$
When $m=1$, we have $\cW=\{0\}$, $\theta=1$, and $X_\Omega=\Omega$.
In this case, given polynomials $\cN_3,\cN_4\in\F_{q^2}[x,y]$ satisfying~\eqref{eq:homog}
and the corresponding polynomials $f_0,\ldots,f_7\in\F_{q^2}[x,y]$,
the condition $\bH_1(\Omega,\bgamma)\bH_1(\Omega,\bgamma)^\dagger=\bO$ holds
if and only if the function $w:\F_{q^2}^2\to\F_q$ defined by $w(P)=\gamma_P^{q+1}$
for $P\in\Omega$ and $w(P)=0$ otherwise satisfies
\begin{equation}\label{eq:base-ortho}
  \sum_{P\in\F_{q^2}^2} w(P)\,f_\ell(P)f_{\ell'}(P)^q=0\text{ for all }0\leq \ell,\ell'\leq 7.
\end{equation}
By contrast, when $m\geq 2$
and $\bgamma$ is constant on each coset $\theta P+\cW^2$ with $P\in\Omega$,
we verify $\bH_m(X_\Omega,\bgamma)\bH_m(X_\Omega,\bgamma)^\dagger=\bO$ directly without imposing~\eqref{eq:base-ortho}.
For any subset $\Omega\subseteq\F_{q^2}^2$ and any $x\in\F_{q^2}$, write $\Omega_x=\{y\in\F_{q^2}:\,(x,y)\in\Omega\}$.
The following theorem explicitly constructs pure stabilizer codes
of minimum distance $6$
from the sets $X_\Omega$ in~\eqref{eq:X-Omega} for all $m\geq 1$.

\begin{theorem}\label{thm:lift}
  Let $q\geq 3$ be a prime power,
  let $m\geq 1$ be an integer,
  and let $\Omega\subseteq\F_{q^2}^2$ satisfy $|\{x\in\F_{q^2}:\,|\Omega_x|\geq 6\}|\geq 4$.
  If $m=1$, assume further that there exist polynomials $\cN_3,\cN_4\in\F_{q^2}[x,y]$ satisfying~\eqref{eq:homog}
  and a function $w:\F_{q^2}^2\to\F_q$ with $\supp(w)=\Omega$ satisfying~\eqref{eq:base-ortho}.
  Then for $X_\Omega$ in~\eqref{eq:X-Omega} and a suitable explicitly chosen vector $\bgamma\in(\F_{q^2}^*)^{X_\Omega}$,
  the parity-check matrix $\bH_m(X_\Omega,\bgamma)$ yields a pure stabilizer code with parameters
  $$
    \dsb{\,|\Omega|q^{4(m-1)},\,|\Omega|q^{4(m-1)}-14m-2,\,6\,}_q.
  $$
\end{theorem}
\begin{proof}
  Let $X_\Omega$ be as in~\eqref{eq:X-Omega}.
  We divide the proof into four steps.
  \begin{enumerate}[label=\emph{Step~\arabic*)},wide]
    \item \emph{We determine $|X_\Omega|$ and construct $\bH_m(X_\Omega,\bgamma)$.}
      For all $(x,y)\in\Omega$ and $(\xi_1,\xi_2)\in\cW^2$, we have $\Tr_{\F_{q^{2m}}/\F_{q^2}}(\theta x+\xi_1)=x$ and $\Tr_{\F_{q^{2m}}/\F_{q^2}}(\theta y+\xi_2)=y$.
      Therefore, the map $((x,y),(\xi_1,\xi_2))\mapsto(\theta x+\xi_1,\theta y+\xi_2)$ is a bijection
      from $\Omega\times\cW^2$ onto $X_\Omega$,
      which gives $|X_\Omega|=|\Omega\times\cW^2|=|\Omega|q^{4(m-1)}$, 
      where $|\Omega|= \sum_{x\in \F_{q^2}}|\Omega_x|\geq 24$.
      We choose a function $w:\F_{q^2}^2\to\F_q$
      with $\supp(w)=\Omega$ by considering three cases.
      \begin{enumerate}[label=\emph{Case~\arabic*:},leftmargin=*]
        \item If $m=1$, let $w$ be the function from the hypothesis of the theorem. 

        \item If $m\geq 2$ and $(q,m)\ne(3,2)$, let $w(P)=1$ for all $P\in\Omega$.

        \item If $(q,m)=(3,2)$, choose $w$ with $\sum_{P\in\Omega}w(P)=0$.
          Note that such a function exists since every integer
          at least $24$ is a sum of integers in $\{2,3\}$,
          while $1+(-1)=1+1+1=0$ in $\F_3$.
      \end{enumerate}
      Since every element of $\F_q^*$ is a $(q+1)$st power
      in $\F_{q^2}^*$, we may select
      for each $P\in\Omega$ a scalar $\tilde{\gamma}_P\in\F_{q^2}^*$ with $\tilde{\gamma}_P^{q+1}=w(P)$,
      and we let $\gamma_{\theta P+(\xi_1,\xi_2)}=\tilde{\gamma}_P$ for all $P\in\Omega$ and $(\xi_1,\xi_2)\in\cW^2$.
      With this $\bgamma$, we form $\bH_m(X_\Omega,\bgamma)$ as in Definition~\ref{def:check-matrix} 
      by taking $\cN_3,\cN_4\in\F_{q^2}[x,y]$ from the hypothesis
      when $m=1$ and any $\cN_3,\cN_4\in\F_{q^{2m}}[x,y]$ satisfying~\eqref{eq:homog} when $m\geq 2$.
      In the latter case,
      such polynomials exist as shown in Section~\ref{subsec:parity-check}.

    \item \emph{We show that $\dim_{\F_{q^2}}\bigl(\cC_m(X_\Omega,\bgamma)\bigr)=7m+1$ and $d\bigl(\cC_m(X_\Omega,\bgamma)\bigr)\geq 8q^{4(m-1)}$.}
      Let $\bc\in\F_{q^2}^{7m+1}\setminus\{\zero\}$ be an arbitrary row vector,
      written as $\bc=\bigl(a_0,(c_{1,t})_{1\leq t\leq m},\ldots,(c_{7,t})_{1\leq t\leq m}\bigr)$,
      and consider the corresponding $\F_{q^2}$-linear combination $\bc\bH_m(X_\Omega,\bgamma)$
      of the rows of $\bH_m(X_\Omega,\bgamma)$.
      Define $a_\ell=\sum_{t=1}^m c_{\ell,t}\beta_t\in\F_{q^{2m}}$ for $1\leq\ell\leq 7$.
      By Definition~\ref{def:check-matrix} and the $\F_{q^2}$-linearity of $\Tr_{\F_{q^{2m}}/\F_{q^2}}$,
      the entry of $\bc\bH_m(X_\Omega,\bgamma)$ indexed by $P\in X_\Omega$ is given by 
      \begin{align*}
        \bigl(\bc\bH_m(X_\Omega,\bgamma)\bigr)_P
        &=a_0\gamma_P+\sum_{\ell=1}^7\sum_{t=1}^m c_{\ell,t}\,\gamma_P\Tr_{\F_{q^{2m}}/\F_{q^2}}\bigl(\beta_t f_\ell(P)\bigr) \\
        &=\gamma_P\Biggl(a_0+\sum_{\ell=1}^7\Tr_{\F_{q^{2m}}/\F_{q^2}}\bigl(a_\ell f_\ell(P)\bigr)\Biggr)=\gamma_P\varphi(P),
      \end{align*}
      which implies that $\bc\bH_m(X_\Omega,\bgamma)=(\gamma_P\varphi(P))_{P\in X_\Omega}$, where $\varphi$ is the polynomial
      \begin{equation}\label{eq:phi-expand}
        \varphi(x,y)=a_0+\sum_{\ell=1}^7\Tr_{\F_{q^{2m}}/\F_{q^2}}\bigl(a_\ell f_\ell(x,y)\bigr)=a_0+\sum_{i=0}^{m-1}\sum_{\ell=1}^7 a_\ell^{q^{2i}}f_\ell(x,y)^{q^{2i}}.
      \end{equation}
      Since $\beta_1,\ldots,\beta_m$ is an $\F_{q^2}$-basis of $\F_{q^{2m}}$, we have $(a_0,a_1,\ldots,a_7)\ne\zero$.
      Note that $f_1,\ldots,f_7$ are homogeneous and $q^2\geq 9>4$.
      Hence, the polynomials $f_\ell^{q^{2i}}$
      for $1\leq\ell\leq 7$ and $0\leq i\leq m-1$ are homogeneous of degrees $\deg(f_\ell)q^{2i}$,
      which lie in pairwise disjoint sets $\{q^{2i},2q^{2i},3q^{2i},4q^{2i}\}$ as $i$ varies.
      For each degree,
      the polynomials of that degree among $f_1,\ldots,f_7$ are $\F_{q^{2m}}$-linearly independent,
      which implies that their $q^{2i}$th powers are also $\F_{q^{2m}}$-linearly independent.
      Thus, $\varphi$ is a nonzero polynomial. 

      Since $\bc\bH_m(X_\Omega,\bgamma)=(\gamma_P\varphi(P))_{P\in X_\Omega}$ and $\gamma_P\ne 0$ for all $P\in X_\Omega$,
      the Hamming weight of $\bc\bH_m(X_\Omega,\bgamma)$ is determined
      by the number of zeros of $\varphi$ in~\eqref{eq:phi-expand} on $X_\Omega$, namely
      $$
        \wt\bigl(\bc\bH_m(X_\Omega,\bgamma)\bigr)=\bigl|\{P\in X_\Omega:\,\varphi(P)\ne 0\}\bigr|=|X_\Omega|-\bigl|\{P\in X_\Omega:\,\varphi(P)=0\}\bigr|.
      $$
      To bound the number of nonzero evaluations of $\varphi$
      on $X_\Omega$, we fix four values $x_0\in\F_{q^2}$ with $|\Omega_{x_0}|\geq 6$.
      For each of the $4q^{2(m-1)}$ pairs $(x_0,\xi)$
      with $x_0$ among these four values and $\xi\in\cW$,
      the points of $X_\Omega$ with first coordinate
      $\theta x_0+\xi$ form the set $\{\theta x_0+\xi\}\times(\theta\Omega_{x_0}+\cW)$ of size $|\Omega_{x_0}|q^{2(m-1)}\geq 6q^{2(m-1)}$,
      and the resulting $4q^{2(m-1)}$ first coordinates are distinct.
      We distinguish three cases according to the coefficients $a_1,\ldots,a_7$.
      \begin{enumerate}[label=\emph{Case~\arabic*:},leftmargin=*]
        \item If $a_1=\cdots=a_7=0$, then $\varphi=a_0\ne 0$ has $|X_\Omega|\geq 24q^{4(m-1)}$ nonzero evaluations on $X_\Omega$.

        \item If $(a_6,a_7)\ne(0,0)$,
          let $j$ be the largest element of $\{3,4\}$ with $a_{j+3}\ne 0$.
          Since $f_{j+3}=\cN_j$, every summand in~\eqref{eq:phi-expand}
          other than $a_{j+3}^{q^{2(m-1)}}\cN_j^{q^{2(m-1)}}$ has total degree less than $jq^{2(m-1)}$.
          With the fact $\cN_j(0,1)=1$, for each of these $4q^{2(m-1)}$ pairs $(x_0,\xi)$,
          the polynomial $\varphi(\theta x_0+\xi,y)\in\F_{q^{2m}}[y]$ has degree $jq^{2(m-1)}$ and leading coefficient $a_{j+3}^{q^{2(m-1)}}\ne 0$.
          Therefore, it has at most $jq^{2(m-1)}$ roots in $\theta\Omega_{x_0}+\cW$.
          It follows that $\varphi$ has at least
          $$
            4q^{2(m-1)}\bigl(6q^{2(m-1)}-jq^{2(m-1)}\bigr)\geq 8q^{4(m-1)}
          $$
          nonzero evaluations on $X_\Omega$.

        \item If $a_6=a_7=0$ and $(a_1,\ldots,a_5)\ne(0,\ldots,0)$, then $\deg(\varphi)\leq 2q^{2(m-1)}$ by~\eqref{eq:phi-expand}.
          If $\varphi(\theta x_0+\xi,y)$ is the zero polynomial in $y$
          for one of these pairs $(x_0,\xi)$, then $x-(\theta x_0+\xi)$ divides $\varphi$.
          Since $\varphi\ne 0$ and the $4q^{2(m-1)}$
          linear polynomials $x-(\theta x_0+\xi)$ are pairwise coprime,
          this happens for at most $\deg(\varphi)\leq 2q^{2(m-1)}$ of the pairs $(x_0,\xi)$,
          and for each of the remaining pairs $(x_0,\xi)$,
          the nonzero polynomial $\varphi(\theta x_0+\xi,y)$ has at most $2q^{2(m-1)}$ roots
          in $\theta\Omega_{x_0}+\cW$.
          Consequently, the number of nonzero evaluations of $\varphi$
          on $X_\Omega$ is at least
          $$
            \bigl(4q^{2(m-1)}-2q^{2(m-1)}\bigr)\bigl(6q^{2(m-1)}-2q^{2(m-1)}\bigr)=8q^{4(m-1)}.
          $$
      \end{enumerate}
      In all three cases,
      we have $\wt\bigl(\bc\bH_m(X_\Omega,\bgamma)\bigr)\geq 8q^{4(m-1)}>0$,
      and in particular $\bc\bH_m(X_\Omega,\bgamma)\ne\zero$.
      Since $\bc\in\F_{q^2}^{7m+1}\setminus\{\zero\}$ is arbitrary,
      the $7m+1$ rows of $\bH_m(X_\Omega,\bgamma)$ are $\F_{q^2}$-linearly independent,
      which yields $\dim_{\F_{q^2}}\bigl(\cC_m(X_\Omega,\bgamma)\bigr)=7m+1$ and $d\bigl(\cC_m(X_\Omega,\bgamma)\bigr)\geq 8q^{4(m-1)}\geq 8$.

    \item \emph{We verify that $\bH_m(X_\Omega,\bgamma)\bH_m(X_\Omega,\bgamma)^\dagger=\bO$.}
      For $m=1$, we have $\gamma_P^{q+1}=w(P)$ and $X_\Omega=\Omega$,
      which makes every entry of $\bH_1(X_\Omega,\bgamma)\bH_1(X_\Omega,\bgamma)^\dagger$ vanish by~\eqref{eq:base-ortho}.
      Assume $m\geq 2$ and fix an $\F_{q^2}$-basis
      $\tau_1,\ldots,\tau_{m-1}$ of $\cW$ to parametrize each coset $\theta P+\cW^2$
      for $P\in\Omega$ by $\theta P+\sum_{t=1}^{m-1}(u_t\tau_t,v_t\tau_t)$ with $\bu=(u_1,\ldots,u_{m-1}),\bv=(v_1,\ldots,v_{m-1})\in\F_{q^2}^{m-1}$.
      Consider any two rows of $\bH_m(X_\Omega,\bgamma)$, not necessarily distinct.
      By Definition~\ref{def:check-matrix}, for each $P\in\Omega$,
      the entry of the $r$th chosen row at $\theta P+\sum_{t=1}^{m-1}(u_t\tau_t,v_t\tau_t)$
      has the form $\tilde{\gamma}_P g_{P,r}(\bu,\bv)$ for $r\in\{1,2\}$,
      where $g_{P,r}(\bu,\bv)$ is either the constant $1$
      or $\Tr_{\F_{q^{2m}}/\F_{q^2}}\bigl(\beta_{i_r} f_{\ell_r}(\theta P+\sum_{t=1}^{m-1}(u_t\tau_t,v_t\tau_t))\bigr)$
      for fixed $1\leq\ell_r\leq 7$ and $1\leq i_r\leq m$ determined by the two chosen rows.
      Since each $f_\ell$ has total degree at most $4$ and $u_t,v_t\in\F_{q^2}$,
      the $\F_{q^2}$-linearity of $\Tr_{\F_{q^{2m}}/\F_{q^2}}$ implies
      that $g_{P,1},g_{P,2}\in\F_{q^2}[u_1,\ldots,u_{m-1},v_1,\ldots,v_{m-1}]$ have total degree at most $4$.
      Hence, $g_{P,1}(\bu,\bv)g_{P,2}(\bu,\bv)^q$ has total degree at most $4(q+1)$ in these $2(m-1)$ variables.
      Since $\tilde{\gamma}_P^{q+1}=w(P)$ and $X_\Omega$ is the disjoint union of the cosets $\theta P+\cW^2$ for $P\in\Omega$,
      the corresponding entry of $\bH_m(X_\Omega,\bgamma)\bH_m(X_\Omega,\bgamma)^\dagger$ is given by
      \begin{equation}\label{eq:coset-gram}
        \sum_{P\in\Omega}\tilde{\gamma}_P^{q+1}\sum_{\bu,\bv\in\F_{q^2}^{m-1}}g_{P,1}(\bu,\bv)g_{P,2}(\bu,\bv)^q
        =\sum_{P\in\Omega}w(P)\sum_{\bu,\bv\in\F_{q^2}^{m-1}}g_{P,1}(\bu,\bv)g_{P,2}(\bu,\bv)^q.
      \end{equation}
      By Lemma~\ref{lem:powersum} applied to each variable, a monomial sums to a nonzero value
      over $\F_{q^2}^{2(m-1)}$ only if every variable has a positive exponent
      divisible by $q^2-1$, which requires total degree at least $2(m-1)(q^2-1)$.
      We now distinguish two cases for $(q,m)$.
      \begin{enumerate}[label=\emph{Case~\arabic*:},leftmargin=*]
        \item If $(q,m)\ne(3,2)$, then either $q\geq 4$ and $m\geq 2$,
          or $q=3$ and $m\geq 3$.
          In either case, $(m-1)(q-1)\geq 3>2$, which gives $4(q+1)<2(m-1)(q^2-1)$.
          Therefore, no monomial in $g_{P,1}(\bu,\bv)g_{P,2}(\bu,\bv)^q$ reaches total degree $2(m-1)(q^2-1)$,
          which implies that the inner sum in~\eqref{eq:coset-gram} vanishes for every $P\in\Omega$,
          and thus~\eqref{eq:coset-gram} equals $0$.

        \item If $(q,m)=(3,2)$, then $4(q+1)=2(m-1)(q^2-1)=16$ 
          and the only monomial of total degree at most $16$
          that can contribute to the inner sum in~\eqref{eq:coset-gram} is $u_1^8v_1^8$.
          Since $\deg(u_1^8v_1^8)=16$, its coefficient in $g_{P,1}(u_1,v_1)g_{P,2}(u_1,v_1)^3$ depends only on the homogeneous parts
          of degree $4$ of $g_{P,1}$ and $g_{P,2}$.
          For each $r\in\{1,2\}$, if $g_{P,r}$ arises from $1$ or $f_{\ell_r}$ with $1\leq\ell_r\leq 6$,
          then $\deg(g_{P,r})\leq 3$ and its homogeneous part of degree $4$ is $0$. 
          If $g_{P,r}$ arises from $f_7=\cN_4$,
          then $\cN_4(\theta P+(u_1\tau_1,v_1\tau_1))-\cN_4(u_1\tau_1,v_1\tau_1)$ has total degree at most $3$ in $(u_1,v_1)$,
          which implies that this part equals $\Tr_{\F_{81}/\F_9}\bigl(\beta_{i_r}\cN_4(u_1\tau_1,v_1\tau_1)\bigr)$.
          In either case, this part does not depend on $P\in\Omega$ for $r\in\{1,2\}$,
          and therefore the coefficient of $u_1^8v_1^8$ in $g_{P,1}(u_1,v_1)g_{P,2}(u_1,v_1)^3$
          is independent of $P\in\Omega$.
          Since $\sum_{u_1,v_1\in\F_9}u_1^8v_1^8=(-1)(-1)=1$ by Lemma~\ref{lem:powersum},
          the inner sum in~\eqref{eq:coset-gram} equals this common coefficient for every $P\in\Omega$.
          Factoring it out of~\eqref{eq:coset-gram} yields a multiple of $\sum_{P\in\Omega}w(P)$,
          which vanishes by the choice of $w$ in \emph{Step~1)}.
      \end{enumerate}
      Hence, $\bH_m(X_\Omega,\bgamma)\bH_m(X_\Omega,\bgamma)^\dagger=\bO$,
      and therefore $\cC_m(X_\Omega,\bgamma)\subseteq\cC_m(X_\Omega,\bgamma)^{\perp_{\rm H}}$ in all cases.

    \item \emph{We determine $d\bigl(\cC_m(X_\Omega,\bgamma)^{\perp_{\rm H}}\bigr)$ and conclude the proof.}
      Choose $x_0\in\F_{q^2}$ with $|\Omega_{x_0}|\geq 6$ and select six distinct elements $y_1,\ldots,y_6\in\Omega_{x_0}$.
      The six points $(\theta x_0,\theta y)=(\theta x_0,0)+y(0,\theta)\in X_\Omega$ for $y\in\{y_1,\ldots,y_6\}\subseteq\F_{q^2}$ have the form required
      in Lemma~\ref{lem:five-indep}.2) with $P_0=(\theta x_0,0)$ and $\bd=(0,\theta)\ne\zero$.
      By Lemma~\ref{lem:five-indep}.2) and \emph{Step~2)},
      $d\bigl(\cC_m(X_\Omega,\bgamma)^{\perp_{\rm H}}\bigr)=6<8q^{4(m-1)}\leq d\bigl(\cC_m(X_\Omega,\bgamma)\bigr)$.
      Since $|\Omega|\geq 24$ and $q\geq 3$, we have $2(7m+1)<|\Omega|q^{4(m-1)}$.
      Based on \emph{Steps~1)--3)}, applying Lemma~\ref{lem:hermitian} immediately yields a pure $\dsb{|\Omega|q^{4(m-1)},|\Omega|q^{4(m-1)}-14m-2,6}_q$ stabilizer code.\qedhere
  \end{enumerate}
\end{proof}

\subsection{Explicit functions for $m=1$ and proofs of the main results}

When $m\geq 2$, all ingredients required by Theorem~\ref{thm:lift} are already available:
any polynomials $\cN_3,\cN_4\in\F_{q^{2m}}[x,y]$ satisfying~\eqref{eq:homog} suffice
and exist as shown in Section~\ref{subsec:parity-check},
and a suitable function $w$ is constructed explicitly in \emph{Step~1)} of its proof.
When $m=1$, however, Theorem~\ref{thm:lift} requires a compatible choice
of polynomials $\cN_3,\cN_4\in\F_{q^2}[x,y]$ satisfying~\eqref{eq:homog}
and a function $w:\F_{q^2}^2\to\F_q$ satisfying~\eqref{eq:base-ortho}
whose support $\Omega=\supp(w)$ satisfies $|\{x\in\F_{q^2}:\,|\Omega_x|\geq 6\}|\geq 4$.

We now construct explicit polynomials $\cN_3,\cN_4$ and functions $w$ for $m=1$. 
Let $4\leq r\leq q^2$ and $r(q^2-\max\{q-5,0\})\leq n\leq rq^2$ be integers.
Choose distinct elements $x_1,\ldots,x_r\in\F_{q^2}$.
Take $c_1,\ldots,c_r\in\F_q^*$ to be $r/2$ pairs $(1,-1)$ when $r$ is even,
and $(r-3)/2$ pairs $(1,-1)$ together with $(1,\epsilon,-1-\epsilon)$
for a fixed $\epsilon\in\F_q\setminus\{0,-1\}$ when $r$ is odd,
which gives $\sum_{i=1}^r c_i=0$.
Since $0\leq rq^2-n\leq r\max\{q-5,0\}$,
we may write $rq^2-n=\sum_{i=1}^r e_i$ with integers $0\leq e_i\leq\max\{q-5,0\}$ for $1\leq i\leq r$. 
\begin{itemize}
  \item When $q\leq 5$, we have $\max\{q-5,0\}=0$ and $e_i=0$,
and we take $p_i(y)=1$ for $1\leq i\leq r$.

  \item When $q\geq 7$, for each $1\leq i\leq r$,
we take $p_i(y)=(y-u_1)^{q-5-e_i}\prod_{j=1}^{e_i}(y-u_j)$
for distinct elements $u_1,\ldots,u_{e_i}\in\F_{q^2}$ if $e_i>0$,
and let $p_i(y)\in\F_{q^2}[y]$ be a monic irreducible polynomial of degree $q-5\geq 2$ if $e_i=0$. 
\end{itemize}
In both cases, each $p_i(y)$ is a monic polynomial of degree $\max\{q-5,0\}$
with exactly $e_i$ distinct roots in $\F_{q^2}$.
We then define the function $w:\F_{q^2}^2\to\F_q$ by
\begin{equation}\label{eq:line-weight-def}
  w(x,y)=\begin{cases}
    c_i\,p_i(y)^{q+1}, & \text{if }x=x_i\text{ for some }1\leq i\leq r,\\
    0, & \text{otherwise.}
  \end{cases}
\end{equation}

\begin{lemma}\label{lem:line-weights}
  Let $q\geq 3$ be a prime power
  and let $\cN_3,\cN_4\in\F_{q^2}[x,y]$ satisfy~\eqref{eq:homog} with $m=1$.
  Assume further that the coefficients of $xy^2$ in $\cN_3$
  and of $x^2y^2$ in $\cN_4$ are $0$
  when $q=3$ and that the coefficient of $xy^3$
  in $\cN_4$ is $0$ when $q=4$.
  Then the following statements hold.
  \begin{enumerate}[label=\textup{\arabic*)},leftmargin=2em]
    \item For every function $\eta:\F_{q^2}\to\F_q$ with $\sum_{x\in\F_{q^2}}\eta(x)=0$, the function $w(x,y)=\eta(x)$ satisfies~\eqref{eq:base-ortho}.

    \item For all integers $4\leq r\leq q^2$ and $r(q^2-\max\{q-5,0\})\leq n\leq rq^2$,
      the function $w:\F_{q^2}^2\to\F_q$ in~\eqref{eq:line-weight-def} satisfies~\eqref{eq:base-ortho},
      and its support $\Omega=\supp(w)$ has size $n$ and satisfies $|\{x\in\F_{q^2}:\,|\Omega_x|\geq 6\}|\geq 4$.
  \end{enumerate}
\end{lemma}
\begin{proof}
  1) We argue as in \emph{Step~3)} of the proof of Theorem~\ref{thm:lift}.
  Fix arbitrary $0\leq\ell,\ell'\leq 7$.
  Writing $P=(x_0,y)$ and substituting $w(x_0,y)=\eta(x_0)$, we obtain
  \begin{equation}\label{eq:line-sum}
    \sum_{P\in\F_{q^2}^2}w(P)f_\ell(P)f_{\ell'}(P)^q=\sum_{x_0\in\F_{q^2}}\eta(x_0)\sum_{y\in\F_{q^2}}f_\ell(x_0,y)f_{\ell'}(x_0,y)^q.
  \end{equation}
  Since $\sum_{x_0\in\F_{q^2}}\eta(x_0)=0$, it suffices to show
  that the inner sum does not depend on $x_0\in\F_{q^2}$.
  Fix any $x_0\in\F_{q^2}$.
  Every term of $f_\ell(x_0,y)f_{\ell'}(x_0,y)^q$ has $y$-exponent $i+qj\leq 4(q+1)$
  with $0\leq i,j\leq 4$.
  By Lemma~\ref{lem:powersum} applied to $\F_{q^2}$, only exponents
  that are positive multiples of $q^2-1$ contribute.
  We consider four cases for $q$.
  \begin{enumerate}[label=\emph{Case~\arabic*:},leftmargin=*]
    \item If $q\geq 7$, then $4(q+1)<q^2-1$ 
      and the inner sum is $0$.

    \item If $q=5$, then $q^2-1=24=4(q+1)$ gives $i+5j=24$,
      i.e., $(i,j)=(4,4)$.
      Only $f_7=\cN_4$ contains a $y^4$ term with coefficient $\cN_4(0,1)=1$.
      Thus, the inner sum is $-1$ for $\ell=\ell'=7$ and $0$ otherwise.

    \item If $q=4$, then $q^2-1=15$ and $4(q+1)=20$
      imply $i+4j=15$, i.e., $(i,j)=(3,3)$.
      Since $\cN_4$ has no $xy^3$ term,
      only $f_6=\cN_3$ contains a $y^3$ term with coefficient $\cN_3(0,1)=1$.
      It follows that the inner sum is $-1=1$ for $\ell=\ell'=6$ and $0$ otherwise.

    \item If $q=3$, then $q^2-1=8$ and $4(q+1)=16$
      yield $i+3j\in\{8,16\}$, i.e., $(i,j)\in\{(2,2),(4,4)\}$.
      Since $\cN_3$ has no $xy^2$ term and $\cN_4$ has no $x^2y^2$ term,
      only $f_5=y^2$ contains a $y^2$ term
      and only $f_7=\cN_4$ contains a $y^4$ term with coefficient $\cN_4(0,1)=1$.
      Again, the inner sum is $-1$ for $\ell=\ell'\in\{5,7\}$ and $0$ otherwise.
  \end{enumerate}
  In summary, the inner sum in~\eqref{eq:line-sum} is independent of $x_0\in\F_{q^2}$ 
  in every case, and therefore~\eqref{eq:line-sum} has value $0$.
  Since $0\leq\ell,\ell'\leq 7$ are arbitrary,
  this proves~\eqref{eq:base-ortho} for $w(x,y)=\eta(x)$.

  2) Let $w:\F_{q^2}^2\to\F_q$ be as in~\eqref{eq:line-weight-def} and let $\Omega=\supp(w)$.
  Recall that $c_i\in\F_q^*$, $\sum_{i=1}^r c_i=0$,
  $0\leq e_i\leq\max\{q-5,0\}$, and $rq^2-n=\sum_{i=1}^r e_i$ in this case.
  For each $1\leq i\leq r$, since $p_i(y)$ has exactly $e_i$ distinct roots in $\F_{q^2}$ and $c_i\ne 0$,
  we have $|\Omega_{x_i}|=q^2-e_i\geq q^2-\max\{q-5,0\}\geq 9>6$,
  while $w(x,y)=0$ for all $x\notin\{x_1,\ldots,x_r\}$.
  This implies that $|\Omega|=\sum_{i=1}^r(q^2-e_i)=n$ and $|\{x\in\F_{q^2}:\,|\Omega_x|\geq 6\}|=r\geq 4$.
  We now verify~\eqref{eq:base-ortho} by the following two cases.
  \begin{enumerate}[label=\emph{Case~\arabic*:},leftmargin=*]
    \item If $q\leq 5$, then $p_i(y)=1$ for $1\leq i\leq r$.
      Hence, $w(x,y)=\eta(x)$ with $\eta(x_i)=c_i$ for $1\leq i\leq r$ and $\eta(x)=0$ elsewhere.
      Since $\sum_{x\in\F_{q^2}}\eta(x)=\sum_{i=1}^r c_i=0$, 
      condition~\eqref{eq:base-ortho} holds immediately by the statement~1) above.

    \item If $q\geq 7$, then for any indices $0\leq\ell,\ell'\leq 7$, we have
      $$
        \sum_{P\in\F_{q^2}^2}w(P)f_\ell(P)f_{\ell'}(P)^q=\sum_{i=1}^r c_i\sum_{y\in\F_{q^2}}p_i(y)^{q+1}f_\ell(x_i,y)f_{\ell'}(x_i,y)^q.
      $$
      For each $1\leq i\leq r$, since $p_i(y)$ is monic of degree $q-5$
      and $f_\ell,f_{\ell'}$ have $y$-degree at most $4$,
      the polynomial $p_i(y)^{q+1}f_\ell(x_i,y)f_{\ell'}(x_i,y)^q$ has $y$-degree at most
      $(q-5)(q+1)+4+4q=q^2-1$, attained solely for $(\ell,\ell')=(7,7)$
      with leading coefficient $\cN_4(0,1)^{q+1}=1$.
      Since this coefficient is independent of $i$,
      Lemma~\ref{lem:powersum} and the same argument as in~1) above imply
      that the inner sum equals $-1$ for $(\ell,\ell')=(7,7)$ and $0$ otherwise,
      and therefore the total sum is a multiple of $\sum_{i=1}^r c_i=0$.
      This proves~\eqref{eq:base-ortho}.\qedhere
  \end{enumerate}
\end{proof}

For $m=1$ and $q\geq 5$, Lemma~\ref{lem:line-weights} applies
to any polynomials $\cN_3,\cN_4\in\F_{q^2}[x,y]$ satisfying~\eqref{eq:homog},
whose existence is shown in Section~\ref{subsec:parity-check}.
For $q\in\{3,4\}$, explicit polynomials satisfying the hypotheses
of Lemma~\ref{lem:line-weights} are given below.
Together with Theorem~\ref{thm:lift}, Lemma~\ref{lem:line-weights}.2) yields an infinite family
of pure $\dsb{n,n-16,6}_q$ stabilizer codes for all $q\geq 3$
and $r(q^2-\max\{q-5,0\})\leq n\leq rq^2$ with $4\leq r\leq q^2$.
By Corollary~\ref{cor:optimal}, as $q$ varies,
they contain an infinite family of stabilizer codes
that are distance-optimal among all $q$-ary quantum codes.
The following two observations motivate constructing
explicit polynomials $\cN_3,\cN_4$ satisfying the hypotheses
of Lemma~\ref{lem:line-weights}
and additional functions $w:\F_{q^2}^2\to\F_q$
satisfying~\eqref{eq:base-ortho} for $q\in\{3,4\}$. 
\begin{itemize}
  \item For $q\geq 7$, the function in~\eqref{eq:line-weight-def}
    already yields support sizes not divisible by $q^2$ such that 
    the resulting stabilizer codes have flexible lengths,
    whereas for $q\in\{3,4,5\}$ it yields only multiples of $q^2$
    since $p_i(y)=1$ for $1\leq i\leq r$.

  \item The lower bound of the best known $5$-ary quantum codes in
    Grassl's tables~\cite{GrasslQuantum} is already at least $6$ for
    every $17\leq n\leq 100$ and every $0\leq\kappa\leq n-16$.
    However, room remains to improve the minimum distances
    of the best known $3$-ary and $4$-ary stabilizer codes
    in Grassl's tables~\cite{GrasslQuantum}.
\end{itemize}

In the following, we fix explicit polynomials $\cN_3,\cN_4\in\F_{q^2}[x,y]$ 
satisfying the hypotheses of Lemma~\ref{lem:line-weights} for $q=3$ and $q=4$, 
and construct additional functions $w:\F_{q^2}^2\to\F_q$ to enlarge the set 
of achievable support sizes beyond multiples of $q^2$. 

First, we consider the case $q=3$. 
Let $\F_9=\F_3(\zeta_1)$ with $\zeta_1^2+\zeta_1-1=0$ and choose
\begin{equation}\label{eq:q3-poly}
  \cN_3(x,y)=y^3+x^2y+\zeta_1 x^3\text{ and }\cN_4(x,y)=y^4-\zeta_1 x^4.
\end{equation}
It can be checked
that $\cN_3(1,y)$ and $\cN_4(1,y)$ are irreducible over $\F_9$,
implying that $\cN_3$ and $\cN_4$ satisfy~\eqref{eq:homog} with $m=1$.
Since $\cN_3$ has no $xy^2$ term
and $\cN_4$ has no $x^2y^2$ term,
they also satisfy the hypotheses of Lemma~\ref{lem:line-weights}.

\begin{lemma}\label{lem:q3-weights}
  Let $\F_9=\F_3(\zeta_1)$ with $\zeta_1^2+\zeta_1-1=0$, and let $\cN_3,\cN_4$ be given by~\eqref{eq:q3-poly}.
  For every integer $73\leq n\leq 80$, there exists an explicit function $w:\F_9^2\to\F_3$ satisfying~\eqref{eq:base-ortho}
  whose support $\Omega=\supp(w)$ has size $n$ and satisfies $|\{x\in\F_9:\,|\Omega_x|\geq 6\}|\geq 4$.
\end{lemma}
\begin{proof}
  We first introduce a family of functions $w:\F_9^2\to\F_3$ satisfying~\eqref{eq:base-ortho}.
  Since $y^4\in\F_3$ for all $y\in\F_9$,
  we may define the functions $\Psi_1,\Psi_2:\F_9^2\to\F_3$ by
  $$
    \Psi_1(x,y)=y^4+\Tr_{\F_9/\F_3}(x^2y^2)\text{ and }\Psi_2(x,y)=\Tr_{\F_9/\F_3}(-\zeta_1 x^6y+x^5y^2-xy^4),
  $$
  and consider functions $w:\F_9^2\to\F_3$ of the form
  \begin{equation}\label{eq:q3-family}
    w(x,y)=\eta(x)+\Tr_{\F_9/\F_3}\bigl(p_1(x)y+p_2(x)y^2\bigr)+e_1\Psi_1(x,y)+e_2\Psi_2(x,y),
  \end{equation}
  where $\eta$ is an $\F_3$-valued function on $\F_9$ with $\sum_{x\in\F_9}\eta(x)=0$,
  $p_1(x)\in\operatorname{span}_{\F_9}\{1,x,x^3,x^4\}$, $p_2(x)\in\operatorname{span}_{\F_9}\{1,x,x^3\}$, and $e_1,e_2\in\F_3$.
  It follows from Lemma~\ref{lem:line-weights}.1) that 
  the term $\eta(x)$ contributes $0$ to~\eqref{eq:base-ortho} for all $0\leq\ell,\ell'\leq 7$.
  By Lemma~\ref{lem:powersum} in each variable, a monomial
  $x^i y^j$ has nonzero sum over $\F_9^2$ only if both $i$
  and $j$ are positive multiples of $8$.
  With this criterion, a direct computation for all $0\leq \ell,\ell'\leq 7$ shows
  that $\Tr_{\F_9/\F_3}(p_1(x)y+p_2(x)y^2)$, $\Psi_1$, and $\Psi_2$ each contribute $0$ to~\eqref{eq:base-ortho}.

We next specialize~\eqref{eq:q3-family} to each $73\leq n\leq 80$.
  Take
  $$
    (p_1(x),p_2(x),e_1,e_2)=\begin{cases}
      (0,1+x^3,-1,0), & \text{if }n\in\{74,77\},\\
      (x^3+(1+\zeta_1)x^4,x^3,0,1), & \text{if }n\in\{75,78\},\\
      (2\zeta_1 x+(1+2\zeta_1)(x^3+x^4),x+\zeta_1 x^3,0,1), & \text{if }n\in\{73,76,79\},\\
      (0,0,1,0), & \text{if }n=80,
    \end{cases}
  $$
  and define $\eta:\F_9\to\F_3$ via Lagrange interpolation by
  $
    \eta(x)=\sum_{a\in\F_9}\eta(a)\bigl(1-(x-a)^8\bigr),
  $
  where the values $\eta(a)\in\F_3$ for each $73\leq n\leq 80$ are given
  by the row of $n$ in Table~\ref{tab:q3-eta} and every row of Table~\ref{tab:q3-eta} sums to $0$ in $\F_3$.
  \begin{table}[!htbp]
    \centering
    \caption{Values of $\eta(a)$ for $q=3$ and $73\leq n\leq 80$ used in the proof of Lemma~\ref{lem:q3-weights}}\label{tab:q3-eta}
          \begin{tabular}{@{}cccccccccc@{}}
        \toprule
        $n$ & $0$ & $1$ & $2$ & $\zeta_1$ & $1+\zeta_1$ & $2+\zeta_1$ & $2\zeta_1$ & $1+2\zeta_1$ & $2+2\zeta_1$\\
        \midrule
        $73$ & $1$ & $1$ & $0$ & $2$ & $2$ & $1$ & $2$ & $1$ & $2$\\
        $74$ & $0$ & $1$ & $1$ & $1$ & $2$ & $2$ & $2$ & $2$ & $1$\\
        $75$ & $1$ & $2$ & $1$ & $1$ & $1$ & $2$ & $1$ & $1$ & $2$\\
        $76$ & $2$ & $1$ & $2$ & $2$ & $2$ & $1$ & $2$ & $1$ & $2$\\
        $77$ & $1$ & $1$ & $1$ & $1$ & $2$ & $1$ & $2$ & $2$ & $1$\\
        $78$ & $1$ & $1$ & $1$ & $1$ & $1$ & $0$ & $1$ & $1$ & $2$\\
        $79$ & $1$ & $2$ & $2$ & $2$ & $2$ & $1$ & $2$ & $1$ & $2$\\
        $80$ & $0$ & $2$ & $2$ & $1$ & $1$ & $2$ & $1$ & $2$ & $1$\\
        \bottomrule
      \end{tabular}%
  \end{table}
  Hence, $w$ has the form~\eqref{eq:q3-family} and satisfies~\eqref{eq:base-ortho}.
  Evaluating $w$ on $\F_9^2$ shows
  that $\Omega=\supp(w)$ has size $|\Omega|=n$ and $|\Omega_{x_0}|\geq 6$ for every $x_0\in\F_9$.
\end{proof}

Second, we consider the case $q=4$.
Let $\F_{16}=\F_2(\zeta_2)$ with $\zeta_2^4=\zeta_2+1$ such that $\F_4=\{0,1,\zeta_2^5,\zeta_2^{10}\}$.
Choose
\begin{equation}\label{eq:q4-poly}
  \cN_3(x,y)=y^3+\zeta_2^2 x^3\text{ and }\cN_4(x,y)=y^4+\zeta_2^5 x^2y^2+\zeta_2 x^3y+x^4.
\end{equation}
As in the case $q=3$,
the polynomials $\cN_3(1,y)$ and $\cN_4(1,y)$ are irreducible over $\F_{16}$,
which shows that $\cN_3$ and $\cN_4$ satisfy~\eqref{eq:homog} with $m=1$.
Moreover, $\cN_4$ has no $xy^3$ term, as required in Lemma~\ref{lem:line-weights}.

\begin{lemma}\label{lem:q4-weights}
  Let $\F_{16}=\F_2(\zeta_2)$ with $\zeta_2^4=\zeta_2+1$,
  and let $\cN_3,\cN_4$ be given by~\eqref{eq:q4-poly}.
  For every integer $52\leq n\leq 251$, there exists an explicit function $w:\F_{16}^2\to\F_4$ satisfying~\eqref{eq:base-ortho}
  whose support $\Omega=\supp(w)$ has size $n$ and satisfies $|\{x\in\F_{16}:\,|\Omega_x|\geq 6\}|\geq 4$.
\end{lemma}
\begin{proof}
  We consider three cases according to the value of $n$.
  \begin{enumerate}[label=\emph{Case~\arabic*:},leftmargin=*]
    \item If $n=55$, define $w(x,y)=\mu(x)+\nu(x)y^5$ for all $(x,y)\in\F_{16}^2$,
      where $\mu(x)=\nu(x)=0$ for $x\notin\{0,1,\zeta_2,1+\zeta_2,\zeta_2^2\}$,
      and $\mu,\nu:\F_{16}\to\F_4$ are defined via Lagrange interpolation by
      $$
      \mu(x)=\sum_{a\in\{0,1,\zeta_2,1+\zeta_2,\zeta_2^2\}}\mu(a)\bigl(1-(x-a)^{15}\bigr)\ \text{and}\ 
      \nu(x)=\sum_{a\in\{0,1,\zeta_2,1+\zeta_2,\zeta_2^2\}}\nu(a)\bigl(1-(x-a)^{15}\bigr),
      $$
      with the nonzero values $\mu(a),\nu(a)\in\F_4^*$ given by Table~\ref{tab:q4-55}.

      \begin{table}[!htbp]
        \centering
        \caption{Values of $\mu(a)$ and $\nu(a)$ for $q=4$ and $n=55$ used in the proof of Lemma~\ref{lem:q4-weights}}\label{tab:q4-55}
                  \begin{tabular}{@{}cccccc@{}}
            \toprule
            $a$ & $0$ & $1$ & $\zeta_2$ & $1+\zeta_2$ & $\zeta_2^2$\\
            \midrule
            $\mu(a)$ & $1$ & $1$ & $1$ & $\zeta_2^5$ & $\zeta_2^{10}$\\
            $\nu(a)$ & $1$ & $1$ & $\zeta_2^{10}$ & $\zeta_2^5$ & $1$\\
            \bottomrule
          \end{tabular}%
      \end{table}

      Since $(y^5)^4=y^5$ for all $y\in\F_{16}$,
      we have $y^5\in\F_4$, and therefore $w$ takes values in $\F_4$.
      The values $\mu(a)$ in Table~\ref{tab:q4-55} sum to $1+1+1+\zeta_2^5+\zeta_2^{10}=0$.
      Hence, the $\mu(x)$ term contributes $0$ to~\eqref{eq:base-ortho} by Lemma~\ref{lem:line-weights}.1).
      For the $\nu(x)y^5$ term and any $0\leq\ell,\ell'\leq 7$, its contribution to~\eqref{eq:base-ortho} is
      \begin{equation}\label{eq:q4-55-nu}
        \sum_{x_0\in\{0,1,\zeta_2,1+\zeta_2,\zeta_2^2\}}\nu(x_0)\sum_{y\in\F_{16}}y^5 f_\ell(x_0,y)f_{\ell'}(x_0,y)^4.
      \end{equation}
      Since $y^5 f_\ell(x,y)f_{\ell'}(x,y)^4$ has $y$-degree at most $25<30$,
      only the $y^{15}$ term contributes in characteristic $2$,
      and by Lemma~\ref{lem:powersum} the inner sum in~\eqref{eq:q4-55-nu}
      equals the coefficient of $y^{10}$ in $f_\ell(x,y)f_{\ell'}(x,y)^4$ evaluated at $x=x_0$.
      In characteristic $2$,
      the $y$-exponents of $f_{\ell'}(x,y)^4$ are multiples of $4$,
      and $i+4j=10$ with $0\leq i,j\leq 4$ holds only for $(i,j)=(2,2)$.
      As the coefficients of $y^2$ in $f_0,\ldots,f_7$ lie in $\operatorname{span}_{\F_{16}}\{1,x^2\}$,
      the coefficient of $y^{10}$ in $f_\ell(x,y)f_{\ell'}(x,y)^4$ lies in $\operatorname{span}_{\F_{16}}\{1,x^2,x^8,x^{10}\}$.
      A direct computation gives $\sum_{x_0}\nu(x_0)x_0^i=0$ for $i\in\{0,2,8,10\}$,
      where $x_0$ runs over $\{0,1,\zeta_2,1+\zeta_2,\zeta_2^2\}$,
      and therefore~\eqref{eq:q4-55-nu} vanishes.
      As a result, condition~\eqref{eq:base-ortho} holds.
      Finally, for each $x_0\in\{0,1,\zeta_2,1+\zeta_2,\zeta_2^2\}$, since $y^5$ takes every nonzero value
      in $\F_4$ five times on $\F_{16}$ and $\mu(x_0),\nu(x_0)\in\F_4^*$,
      the equation $\mu(x_0)+\nu(x_0)y^5=0$ has $5$ solutions $y\in\F_{16}$.
      Hence, the set $\Omega=\supp(w)$ satisfies $|\Omega_{x_0}|=16-5=11>6$ for 
      all these five values of $x_0$. 
      It also follows that $|\Omega|=5\cdot 11=55$. 

    \item If $n\in\{54,56,57\}$, let $w(x,y)=0$ for $x\notin\F_4$
      and define $w(x,y)\in\F_4$ on $\F_4\times\F_{16}$ by
      $$
        w(x,y)=\begin{cases}
          x^3+\Tr_{\F_{16}/\F_4}(\zeta_2^2 x^2y+\zeta_2^2 y^3), & \text{if }n=54,\\
          \zeta_2^5+\Tr_{\F_{16}/\F_4}(\zeta_2^2 y+\zeta_2^3 y^3), & \text{if }n=56,\\
          \zeta_2^5 y^{10}+x^2 y^5+\Tr_{\F_{16}/\F_4}\bigl((1+\zeta_2)xy^6\bigr), & \text{if }n=57.
        \end{cases}
      $$
      Since $x,\zeta_2^5\in\F_4$ and $y^5\in\F_4$ for all $y\in\F_{16}$,
      each of these three functions takes values in $\F_4$.
      By Lemma~\ref{lem:powersum} on $\F_4$ and $\F_{16}$ in characteristic $2$,
      a monomial $x^i y^j$ sums to $1$ over $\F_4\times\F_{16}$
      if $i>0$ is divisible by $3$ and $j>0$ is divisible
      by $15$, and sums to $0$ otherwise.
      Applying this criterion to each of the three functions verifies~\eqref{eq:base-ortho},
      and evaluating $w$ on $\F_4\times\F_{16}$ shows
      that $\Omega=\supp(w)$ has size $|\Omega|=n$ and $|\Omega_{x_0}|\geq 12$ for every $x_0\in\F_4$.

    \item If $n\in\{52,53\}\cup\{58,59,\ldots,251\}$,
      denote by $w_{55}$ the function $w$ in Case~1
      and by $w_k$ the function $w$ in Case~2
      for each $k\in\{54,56,57\}$.
      Take $w_0\in\{w_{54},w_{55},w_{56},w_{57}\}$.
      Let $S=\{0,1,\zeta_2,1+\zeta_2,\zeta_2^2\}$ when $w_0=w_{55}$
      and $S=\F_4=\{0,1,\zeta_2^5,\zeta_2^{10}\}$ otherwise, ordered as listed.
      Define 
      $$w(x,y)=w_0(x,y)+\eta(x)$$
      for any function $\eta:\F_{16}\to\F_4$
      satisfying $\sum_{x\in\F_{16}}\eta(x)=0$.
      Then $w$ satisfies~\eqref{eq:base-ortho} by $\F_4$-linearity
      and Lemma~\ref{lem:line-weights}.1).
      Let 
      \begin{gather*}
        s_{\mathrm{in}}=\sum_{x\in S}\eta(x),\ 
        b_1=|\{(x,y)\in S\times\F_{16}:\,w_0(x,y)+\eta(x)\ne 0\}|,\\
        \text{and }b_2=|\{x\in\F_{16}\setminus S:\,\eta(x)\ne 0\}|.
      \end{gather*}
      Then $|\Omega|=b_1+16b_2$,
      and direct evaluation gives $|\{y\in\F_{16}:\,w_0(x,y)\ne c\}|\geq 10>6$
      for all $w_0$, $x\in S$ and $c\in\F_4$.
      Since $w(x,y)=w_0(x,y)+\eta(x)$, taking $c=-\eta(x)$ gives $|\Omega_x|\geq 10>6$ for every $x\in S$,
      while $|\Omega_x|=16$ for each of the $b_2$ elements $x\in\F_{16}\setminus S$ with $\eta(x)\ne 0$,
      which implies $|\{x\in\F_{16}:\,|\Omega_x|\geq 6\}|=|S|+b_2\geq 4$.
      For any subset $T\subseteq\F_{16}$, denote by $\eta|_T$ the restriction of $\eta$ to $T$.
      Thus, for each $n\in\{52,53\}\cup\{58,59,\ldots,251\}$, it remains to choose $w_0\in\{w_{54},w_{55},w_{56},w_{57}\}$
      and construct a function $\eta:\F_{16}\to\F_4$ satisfying $\sum_{x\in\F_{16}}\eta(x)=0$ and $b_1+16b_2=n$.
      Since $\F_4$ has characteristic $2$,
      extending a given $\eta|_S$ to $\eta:\F_{16}\to\F_4$ requires choosing $\eta|_{\F_{16}\setminus S}$ with $b_2$ nonzero values summing to $-s_{\mathrm{in}}=s_{\mathrm{in}}$.
      \begin{itemize}
        \item For $b_2=0$, such a choice of $\eta|_{\F_{16}\setminus S}$ exists
          if and only if $s_{\mathrm{in}}=0$.

        \item For $b_2=1$, such a choice of $\eta|_{\F_{16}\setminus S}$ exists
          if and only if $s_{\mathrm{in}}\ne 0$.

        \item For $2\leq b_2\leq 16-|S|$, such a choice of $\eta|_{\F_{16}\setminus S}$ exists for every sum $s_{\mathrm{in}}\in\F_4$
          by setting $b_2-2$ nonzero values to $1$,
          letting $t=s_{\mathrm{in}}-(b_2-2)\cdot 1\in\F_4$,
          choosing $u\in\F_4\setminus\{0,t\}$,
          and then setting the remaining two nonzero values to $u$ and $t-u$.
      \end{itemize}
      As a result, $\eta:\F_{16}\to\F_4$ can be defined via Lagrange interpolation by
      $\eta(x)=\sum_{z\in\F_{16}}\eta(z)\bigl(1-(x-z)^{15}\bigr)$,
      where $w_0$, $\eta|_S$, $s_{\mathrm{in}}$, $b_1$, and $b_2$ are listed in Table~\ref{tab:q4-eta},
      grouped by $n\bmod 16$ since $n=b_1+16b_2\equiv b_1\pmod{16}$, and $\eta|_{\F_{16}\setminus S}$ is specified above. 

      \begin{table}[!htbp]
        \centering
        \caption{Values of $w_0$, $\eta|_S$, $s_{\mathrm{in}}$, $b_1$, and $b_2$ for $q=4$ and $n\in\{52,53\}\cup\{58,59,\ldots,251\}$ used in the proof of Lemma~\ref{lem:q4-weights}}\label{tab:q4-eta}
                  \resizebox{\textwidth}{!}{%
            \begin{tabular}{@{}cccccc|@{\hspace{1.4em}}cccccc@{}}
            \toprule
            $n\bmod 16$ & $w_0$ & $\eta|_S$ & $s_{\mathrm{in}}$ & $b_1$ & $b_2$ & $n\bmod 16$ & $w_0$ & $\eta|_S$ & $s_{\mathrm{in}}$ & $b_1$ & $b_2$\\
            \midrule
            $0$ & $w_{54}$ & $(0,0,1,\zeta_2^5)$ & $\zeta_2^{10}$ & $48$ & $\{1,2,\ldots,12\}$ & $8$ & $w_{54}$ & $(\zeta_2^5,0,0,1)$ & $\zeta_2^{10}$ & $56$ & $\{1,2,\ldots,12\}$\\
            $1$ & $w_{57}$ & $(0,0,\zeta_2^5,1)$ & $\zeta_2^{10}$ & $49$ & $\{1,2,\ldots,12\}$ & $9$ & $w_{57}$ & $(0,0,0,\zeta_2^5)$ & $\zeta_2^5$ & $57$ & $\{1,2,\ldots,12\}$\\
            $2$ & $w_{54}$ & $(0,0,0,\zeta_2^5)$ & $\zeta_2^5$ & $50$ & $\{1,2,\ldots,12\}$ & $10$ & $w_{54}$ & $(0,\zeta_2^5,\zeta_2^5,\zeta_2^5)$ & $\zeta_2^5$ & $42$ & $\{1,2,\ldots,12\}$\\
            $3$ & $w_{55}$ & $(0,1,1,0,\zeta_2^{10})$ & $\zeta_2^{10}$ & $67$ & $\{1,2,\ldots,11\}$ & $10$ & $w_{54}$ & $(\zeta_2^5,0,0,0)$ & $\zeta_2^5$ & $58$ & $\{12\}$\\
            $3$ & $w_{55}$ & $(0,0,1,\zeta_2^5,\zeta_2^{10})$ & $0$ & $67$ & $\{0\}$ & $11$ & $w_{55}$ & $(0,0,0,0,\zeta_2^{10})$ & $\zeta_2^{10}$ & $59$ & $\{1,2,\ldots,11\}$\\
            $4$ & $w_{54}$ & $(0,0,0,1)$ & $1$ & $52$ & $\{1,2,\ldots,12\}$ & $11$ & $w_{55}$ & $(0,0,0,\zeta_2^5,\zeta_2^5)$ & $0$ & $59$ & $\{0\}$\\
            $4$ & $w_{56}$ & $(0,0,\zeta_2^5,\zeta_2^5)$ & $0$ & $52$ & $\{0\}$ & $11$ & $w_{55}$ & $(1,1,1,\zeta_2^5,\zeta_2^{10})$ & $0$ & $75$ & $\{11\}$\\
            $5$ & $w_{57}$ & $(0,0,0,1)$ & $1$ & $53$ & $\{1,2,\ldots,12\}$ & $12$ & $w_{54}$ & $(0,1,\zeta_2^5,\zeta_2^5)$ & $1$ & $44$ & $\{1,2,\ldots,12\}$\\
            $5$ & $w_{57}$ & $(0,0,1,1)$ & $0$ & $53$ & $\{0\}$ & $13$ & $w_{57}$ & $(0,1,\zeta_2^5,1)$ & $\zeta_2^5$ & $45$ & $\{1,2,\ldots,12\}$\\
            $6$ & $w_{56}$ & $(0,0,0,\zeta_2^5)$ & $\zeta_2^5$ & $54$ & $\{1,2,\ldots,12\}$ & $14$ & $w_{54}$ & $(0,1,1,\zeta_2^5)$ & $\zeta_2^5$ & $46$ & $\{1,2,\ldots,12\}$\\
            $7$ & $w_{55}$ & $(0,0,0,0,1)$ & $1$ & $55$ & $\{1,2,\ldots,11\}$ & $15$ & $w_{55}$ & $(0,0,0,\zeta_2^5,\zeta_2^{10})$ & $1$ & $63$ & $\{1,2,\ldots,11\}$\\
            $7$ & $w_{55}$ & $(0,1,1,\zeta_2^5,\zeta_2^{10})$ & $1$ & $71$ & $\{11\}$ & $15$ & $w_{55}$ & $(0,1,1,0,0)$ & $0$ & $63$ & $\{0\}$\\
            \bottomrule
            \end{tabular}%
          }%
        \par\smallskip\noindent\parbox{\textwidth}{\footnotesize \emph{Note:} 
        In this table, $S=\{0,1,\zeta_2,1+\zeta_2,\zeta_2^2\}$ if $w_0=w_{55}$ and $S=\F_4=\{0,1,\zeta_2^5,\zeta_2^{10}\}$ otherwise, ordered as listed, and each choice of $b_2$ from the listed set yields length $n=b_1+16b_2$.}
      \end{table}
  \end{enumerate}
  The three cases together cover every integer $52\leq n\leq 251$ and we 
  have completed the whole proof.
\end{proof}

We are now ready to prove Theorem~\ref{thm:main} and Corollary~\ref{cor:optimal}.

\begin{proof}[Proof of Theorem~\ref{thm:main}]
  We distinguish the cases $m=1$ and $m\geq 2$ as follows.
  \begin{enumerate}[label=\emph{Case~\arabic*:},leftmargin=*]
    \item If $m=1$, let $n\in\cI_q$.
      We choose $\cN_3,\cN_4\in\F_{q^2}[x,y]$ by~\eqref{eq:q3-poly} when $q=3$,
      by~\eqref{eq:q4-poly} when $q=4$,
      and as any polynomials satisfying~\eqref{eq:homog} when $q\geq 5$,
      which exist as shown in Section~\ref{subsec:parity-check}.
      In every case, these polynomials satisfy the hypotheses of Lemma~\ref{lem:line-weights}.
      If $n$ satisfies condition~(i) in the definition of $\cI_q$,
      then by Lemma~\ref{lem:line-weights}.2) the function $w:\F_{q^2}^2\to\F_q$ in~\eqref{eq:line-weight-def} satisfies~\eqref{eq:base-ortho}
      and its support $\Omega$ has size $n$ and satisfies $|\{x\in\F_{q^2}:\,|\Omega_x|\geq 6\}|\geq 4$.
      If $n$ satisfies condition~(ii) or~(iii), such a function is given
      by Lemma~\ref{lem:q3-weights} when $q=3$ and by Lemma~\ref{lem:q4-weights} when $q=4$.
      In both cases,
      applying Theorem~\ref{thm:lift} with $m=1$ gives a pure $\dsb{n,n-16,6}_q$ stabilizer code. 

    \item If $m\geq 2$, let $24\leq n\leq q^4$.
      Since $q^2\geq 9$, choose four distinct elements $x_1,\ldots,x_4\in\F_{q^2}$,
      select six points on each line $x=x_i$ for $1\leq i\leq 4$,
      and adjoin any $n-24$ remaining points of $\F_{q^2}^2$ to form a subset $\Omega\subseteq\F_{q^2}^2$ of size $n$
      with $|\{x\in\F_{q^2}:\,|\Omega_x|\geq 6\}|\geq 4$.
      The required stabilizer code follows from Theorem~\ref{thm:lift}.\qedhere
  \end{enumerate}
\end{proof}

\begin{proof}[Proof of Corollary~\ref{cor:optimal}]
  Since $n\in\cI_q$, inspecting conditions~(i)--(iii) gives $n\geq 36$,
  which implies $q^{n-16}>1$.
  Assume for contradiction
  that an $((n,q^{n-16},\delta))_q$ quantum code exists for some $\delta\geq 7$.
  Let $B=\{\bu\in\F_{q^2}^n:\,\wt(\bu)\leq 3\}$
  and let $V=|B|=\sum_{s=0}^{3}\binom{n}{s}(q^2-1)^s$.
  By coordinate symmetry, the number $M=|\{\bu\in B:\,u_j\ne 0\}|$
  does not depend on $1\leq j\leq n$,
  and double counting gives $nM=\sum_{\bu\in B}\wt(\bu)\leq 3V$.

  Let $f(x)=\sum_{i=0}^{n}f_i K_i(x)$ 
  with $f_i=\bigl(\sum_{r=0}^{3}K_r(i)\bigr)^2\geq 0$ for $0\leq i\leq n$, 
  where $K_i(x)$ is the Krawtchouk polynomial in~\eqref{eq:K}.
  For each $0\leq t\leq n$, fix a vector $\bv=(v_1,\ldots,v_n)\in\F_{q^2}^n$
  of weight $\wt(\bv)=t$.
  Since $B\cap(\bv+B)=\{\bu\in\F_{q^2}^n:\,\wt(\bu)\leq 3,\,\wt(\bu-\bv)\leq 3\}$,
  it follows from Lemma~\ref{lem:inter} that
  $$
    f(t)=\sum_{r=0}^{3}\sum_{s=0}^{3}\sum_{i=0}^{n}K_r(i)K_s(i)K_i(t)
    =q^{2n}\bigl|B\cap(\bv+B)\bigr|.
  $$
  If $t\geq 7$, then the triangle inequality implies $B\cap(\bv+B)=\emptyset$
  and $f(t)=0$.
  At $t=0$, we have $f(0)=q^{2n}V$ and $f_0=V^2>0$,
  which gives $f(0)/f_0=q^{2n}/V$.
  Now let $1\leq t\leq 6$ and choose $j\in \supp(\bv)$.
  Every $\bu\in B\cap(\bv+B)$ satisfies $u_j\ne 0$ or $u_j-v_j\ne 0$,
  which yields $|B\cap(\bv+B)|\leq 2M\leq 6V/n\leq V/6$
  and $0\leq f(t)\leq\frac{1}{6}q^{2n}V$.
  Moreover, since $\binom{t}{s}\binom{n-t}{r-s}(q^2-1)^r$ vectors $\bu\in\F_{q^2}^n$
  of weight $r$ satisfy $|\supp(\bu)\cap \supp(\bv)|=s$,
  summing the definition of $K_r(t)$ over $0\leq r\leq 3$ gives
  \begin{align*}
    \sum_{r=0}^{3}K_r(t)
    &=\sum_{\bu\in B}\Bigl(-\frac{1}{q^2-1}\Bigr)^{|\supp(\bu)\cap \supp(\bv)|}
    \geq V-\frac{q^2}{q^2-1}tM\\
    &\geq\Bigl(1-\frac{3q^2t}{n(q^2-1)}\Bigr)V
    \geq\Bigl(1-\frac{9}{8}\cdot\frac{18}{36}\Bigr)V=\frac{7}{16}V,
  \end{align*}
  where at most $tM$ vectors $\bu\in B$ meet $\supp(\bv)$
  and each contributes at least $-1/(q^2-1)$ instead of $1$ since $q^2-1\geq 8$.
  Thus, $f_t=\bigl(\sum_{r=0}^{3}K_r(t)\bigr)^2\geq\frac{49}{256}V^2>\frac{1}{6}V^2>0$
  and $f(t)/f_t<q^{2n}/V=f(0)/f_0$ for all $1\leq t\leq 6$.
  Applying Lemma~\ref{lem:lp-bound} with $K=q^{n-16}$
  and $S=\{0,1,\ldots,6\}\subseteq\{0,1,\ldots,\delta-1\}$
  immediately yields $q^{n-16}\leq q^{-n}f(0)/f_0=q^n/V$, contradicting~\eqref{eq:opt-cond}. 
  Therefore, there is no $((n,q^{n-16},\delta))_q$ quantum code
  for any $\delta\geq 7$,
  and the $\dsb{n,n-16,6}_q$ stabilizer code in Theorem~\ref{thm:main}
  with $m=1$ is distance-optimal.
  Moreover, taking $r=q^2$ in condition~(i) gives $q^4\in\cI_q$, and
  a direct verification shows that 
  condition~\eqref{eq:opt-cond} holds for $n=q^4$
  and every prime power $q\geq 3$. 
\end{proof}

\section{Comparison of parameters}\label{sec:tables}

In this section, we compare our stabilizer codes
with known explicit infinite families of $q$-ary stabilizer codes
of minimum distance at least $6$
and with the known constructions of stabilizer codes
in Grassl's tables~\cite{GrasslQuantum}.

\subsection{Infinite families of stabilizer codes}

For unbounded lengths,
several constructions yield stabilizer codes
whose parameters lie outside the range of Theorem~\ref{thm:main}.
For example, qudit surface codes~\cite{BB07}, 
quantum algebraic-geometric codes~\cite{CLX05,JX12}, 
and quantum low-density parity-check codes~\cite{TZ14}
are constructed for minimum distances
that grow with the length,
and their dimensions are either constant
or differ from the length
by a term proportional to the length.
Quantum evaluation codes at trace roots~\cite{GHR19}
also have unbounded lengths,
whereas for minimum distance at least $6$
their exact dimensions depend on classical subfield subcodes
and are not given by an explicit formula
for general $q\geq 3$.
In what follows, for minimum distance at least $6$,
we focus on the main explicit infinite families of $q$-ary stabilizer codes
with unbounded lengths arising from
primitive narrow-sense Hermitian BCH codes~\cite{Aly,Ketkar}
and their extensions~\cite{Ketkar},
quantum Reed-Muller codes~\cite{SK2005},
and nonprimitive cyclic and constacyclic BCH codes~\cite{Aly,LaGuardia14,LWKL25,WZ26,ZLWY21}.
We compare the stabilizer codes in Theorem~\ref{thm:main}
with these families in terms of length and dimension as follows.
\begin{itemize}[leftmargin=2em]
  \item When $m=1$, Theorem~\ref{thm:main} yields finitely many lengths
    $n\in\cI_q$ up to $q^4$ for fixed $q\geq 3$,
    and a comparison with known finite-length stabilizer codes
    is given in Section~\ref{subsec:grassl}.
    When $m\geq 2$, the lengths $nq^{4(m-1)}$ with $24\leq n\leq q^4$
    in Theorem~\ref{thm:main} are all multiples of $q^4$
    up to the maximum length $q^{4m}$.
    Note that all the unextended cyclic and constacyclic BCH constructions
    in~\cite{Aly,Ketkar,LaGuardia14,LWKL25,WZ26,ZLWY21}
    require lengths coprime to $q$, 
    thereby covering neither length $q^{4m}$
    nor any length in Theorem~\ref{thm:main} when $m\geq 2$.
    Moreover, the extended primitive BCH constructions in~\cite{Ketkar}
    and the quantum Reed-Muller constructions in~\cite[Theorem~2, Corollary~3]{SK2005}
    only yield lengths that are powers of $q$.
    Although puncturing constructions in~\cite{Ketkar,SK2005} yield additional 
    lengths beyond powers of $q$,
    for minimum distance at least $6$ they provide only lower bounds on the dimensions
    that remain strictly smaller than the dimensions in Theorem~\ref{thm:main}
    at the same lengths.

  \item At the maximum length $q^{4m}$ of Theorem~\ref{thm:main},
    Table~\ref{tab:asymptotic} compares our construction
    with the extended primitive narrow-sense Hermitian BCH stabilizer codes
    in~\cite[Corollary~53]{Ketkar} with $2m$ in place of $m$ and $\delta=5$,
    and the Hermitian quantum Reed-Muller codes in~\cite[Theorem~2]{SK2005}
    with $2m$ in place of $m$ and $\nu=4$.
    For every $m\geq 1$,
    we have $14m+2<16m+2$ and $14m+2<2\binom{2m+4}{4}$.
    Hence, at length $q^{4m}$,
    the $\dsb{q^{4m},q^{4m}-14m-2,6}_q$ stabilizer codes
    from Theorem~\ref{thm:main} encode $2m$ more logical qudits
    than those in~\cite[Corollary~53]{Ketkar},
    and strictly more logical qudits
    than those in~\cite[Theorem~2]{SK2005}
    whenever $m(q-1)\geq 3$.
    For the corresponding CSS constructions at length $q^{4m}$
    with minimum distance at least $6$,
    extended primitive narrow-sense CSS BCH stabilizer codes
    from designed distance $5$ in~\cite{Ketkar}
    have dimension at most $q^{4m}-24m-2<q^{4m}-14m-2$,
    while any CSS quantum Reed-Muller code in~\cite[Corollary~3]{SK2005}
    has order $\nu\geq 2$. 
    As a result, they can only encode at most $q^{4m}-2\binom{4m+2}{2}=q^{4m}-(4m+1)(4m+2)<q^{4m}-14m-2$ 
    logical qudits. 
\end{itemize}

\begin{table}[!htbp]
  \centering\renewcommand{\arraystretch}{1.3}
  \caption{Parameters of explicit infinite families of $q$-ary stabilizer codes of minimum distance at least $6$}\label{tab:asymptotic}
      \resizebox{\textwidth}{!}{%
      \begin{tabular}{@{}llll@{}}
        \toprule
        Family & Parameters & Conditions & Ref.\\
        \midrule
        Extended quantum BCH codes & $\dsb{q^{4m},q^{4m}-16m-2,\geq 6}_q$ & -- & \cite[Corollary~53]{Ketkar}\\
        \midrule
        Quantum Reed-Muller codes & $\dsb{q^{4m},q^{4m}-2\binom{2m+4}{4},6}_q$ & $m(q-1)\geq 3$ & \cite[Theorem~2]{SK2005}\\
        \midrule
        \multirow{2}{*}{Our construction} & \multirow{2}{*}{$\dsb{nq^{4(m-1)},nq^{4(m-1)}-14m-2,6}_q$} & $m=1$ and $n\in\cI_q$ & \multirow{2}{*}{Theorem~\ref{thm:main}}\\
        & & $m\geq 2$ and $24\leq n\leq q^4$ & \\
        \bottomrule
      \end{tabular}%
    }%
  \par\smallskip\noindent\parbox{\textwidth}{\footnotesize \emph{Note:} 
  Throughout this table, $q\geq 3$ is a prime power and $m\geq 1$ is an integer.}
\end{table}

\subsection{Improved stabilizer codes compared with Grassl's tables}\label{subsec:grassl}

Note that Grassl's tables of quantum stabilizer codes~\cite{GrasslQuantum} 
cover lengths $n\leq 256$ for $q=2$
and $n\leq 100$ for $q\in\{3,4,5,7,8\}$.
For each length $n$ and dimension $\kappa$,
these tables give a lower bound and an upper bound
on the largest minimum distance of a corresponding $q$-ary stabilizer code,
where the lower bound is attained by a known construction.
In the following, 
an $\dsb{n,\kappa,\delta}_q$ stabilizer code is called \emph{improved}
if it has a larger minimum distance $\delta$ than the largest minimum distance 
of known $q$-ary stabilizer codes with the same length and dimension.

Since the stabilizer codes in Theorem~\ref{thm:main} have length at least 
$24q^4>100$ with $m\geq 2$ and 
$\min(\cI_q)=4(q^2-q+5)\geq 188$ for $q\geq 7$ and $m=1$,
we restrict our attention to $q\in\{3,4,5\}$ and $m=1$.  
For $q=5$, the only such length is $n=100$,
where Theorem~\ref{thm:main} gives a $\dsb{100,84,6}_5$
stabilizer code.
However, Grassl's tables~\cite{GrasslQuantum} have recorded
$\dsb{100,86,6}_5$ and $\dsb{100,84,6}_5$ stabilizer codes.
Hence, our $\dsb{100,84,6}_5$ stabilizer code does not improve~\cite{GrasslQuantum}. 
We therefore compare our $q$-ary stabilizer codes
with the known ones of the same length and dimension in~\cite{GrasslQuantum}
by their minimum distances for $q\in\{3,4\}$,
and find $102$ newly improved stabilizer codes.
More details are given below. 

\begin{table}[!htb]
  \centering
  \caption{Parameters of $102$ improved ternary and quaternary stabilizer codes compared with~\cite{GrasslQuantum}}\label{tab:records}
      \resizebox{\textwidth}{!}{%
      \begin{tabular}{@{}cccc|@{\hspace{1.4em}}cccc|@{\hspace{1.4em}}cccc@{}}
      \toprule
      No. & Parameter & Bound & Source & No. & Parameter & Bound & Source & No. & Parameter & Bound & Source\\
      \midrule
      \multicolumn{12}{c}{$q=3$}\\
      \midrule
      1 & $\dsb{72,56,6}_3$ & 5--7 & T & 10 & $\dsb{76,58,6}_3$ & 5--8 & L(5) & 19 & $\dsb{78,61,6}_3$ & 5--7 & L(16)\\
      2 & $\dsb{73,56,6}_3$ & 5--7 & L(1) & 11 & $\dsb{76,59,6}_3$ & 5--7 & L(8) & 20 & $\dsb{78,62,6}_3$ & 5--7 & T\\
      3 & $\dsb{73,57,6}_3$ & 5--7 & T & 12 & $\dsb{76,60,6}_3$ & 5--7 & T & 21 & $\dsb{79,60,6}_3$ & 5--8 & L(12)\\
      4 & $\dsb{74,57,6}_3$ & 5--7 & L(3) & 13 & $\dsb{77,58,6}_3$ & 5--8 & L(5) & 22 & $\dsb{79,61,6}_3$ & 5--8 & L(16)\\
      5 & $\dsb{74,58,6}_3$ & 5--7 & T & 14 & $\dsb{77,59,6}_3$ & 5--8 & L(8) & 23 & $\dsb{79,62,6}_3$ & 5--7 & L(20)\\
      6 & $\dsb{75,57,6}_3$ & 5--8 & L(3) & 15 & $\dsb{77,60,6}_3$ & 5--7 & L(12) & 24 & $\dsb{79,63,6}_3$ & 5--6 & T\\
      7 & $\dsb{75,58,6}_3$ & 5--7 & L(5) & 16 & $\dsb{77,61,6}_3$ & 5--7 & T & 25 & $\dsb{81,65,6}_3$ & 5--6 & T\\
      8 & $\dsb{75,59,6}_3$ & 5--7 & T & 17 & $\dsb{78,59,6}_3$ & 5--8 & L(8) & 26 & $\dsb{82,65,6}_3$ & 5--7 & L(25)\\
      9 & $\dsb{76,57,6}_3$ & 5--8 & L(3) & 18 & $\dsb{78,60,6}_3$ & 5--8 & L(12) &  & & & \\
      \midrule
      \multicolumn{12}{c}{$q=4$}\\
      \midrule
      27 & $\dsb{54,38,6}_4$ & 5--8 & T & 53 & $\dsb{76,59,6}_4$ & 5--8 & L(52) & 79 & $\dsb{89,72,6}_4$ & 5--8 & L(78)\\
      28 & $\dsb{55,38,6}_4$ & 5--8 & L(27) & 54 & $\dsb{76,60,6}_4$ & 5--8 & T & 80 & $\dsb{89,73,6}_4$ & 5--7 & T\\
      29 & $\dsb{55,39,6}_4$ & 5--8 & T & 55 & $\dsb{77,60,6}_4$ & 5--8 & L(54) & 81 & $\dsb{90,73,6}_4$ & 5--8 & L(80)\\
      30 & $\dsb{56,39,6}_4$ & 5--8 & L(29) & 56 & $\dsb{77,61,6}_4$ & 5--8 & T & 82 & $\dsb{90,74,6}_4$ & 5--7 & T\\
      31 & $\dsb{56,40,6}_4$ & 5--8 & T & 57 & $\dsb{78,61,6}_4$ & 5--8 & L(56) & 83 & $\dsb{91,74,6}_4$ & 5--8 & L(82)\\
      32 & $\dsb{57,40,6}_4$ & 5--8 & L(31) & 58 & $\dsb{78,62,6}_4$ & 5--7 & T & 84 & $\dsb{91,75,6}_4$ & 5--7 & T\\
      33 & $\dsb{57,41,6}_4$ & 5--8 & T & 59 & $\dsb{79,62,6}_4$ & 5--8 & L(58) & 85 & $\dsb{92,75,6}_4$ & 5--8 & L(84)\\
      34 & $\dsb{59,43,6}_4$ & 5--8 & T & 60 & $\dsb{79,63,6}_4$ & 5--7 & T & 86 & $\dsb{92,76,6}_4$ & 5--7 & T\\
      35 & $\dsb{60,44,6}_4$ & 5--8 & T & 61 & $\dsb{80,63,6}_4$ & 5--8 & L(60) & 87 & $\dsb{93,76,6}_4$ & 5--8 & L(86)\\
      36 & $\dsb{67,51,6}_4$ & 5--8 & T & 62 & $\dsb{80,64,6}_4$ & 5--7 & T & 88 & $\dsb{93,77,6}_4$ & 5--7 & T\\
      37 & $\dsb{68,51,6}_4$ & 5--8 & L(36) & 63 & $\dsb{81,64,6}_4$ & 5--8 & L(62) & 89 & $\dsb{94,77,6}_4$ & 5--8 & L(88)\\
      38 & $\dsb{68,52,6}_4$ & 5--8 & T & 64 & $\dsb{81,65,6}_4$ & 5--7 & T & 90 & $\dsb{94,78,6}_4$ & 5--7 & T\\
      39 & $\dsb{69,52,6}_4$ & 5--8 & L(38) & 65 & $\dsb{82,65,6}_4$ & 5--8 & L(64) & 91 & $\dsb{95,78,6}_4$ & 5--8 & L(90)\\
      40 & $\dsb{69,53,6}_4$ & 5--8 & T & 66 & $\dsb{82,66,6}_4$ & 5--7 & T & 92 & $\dsb{95,79,6}_4$ & 5--7 & T\\
      41 & $\dsb{70,53,6}_4$ & 5--8 & L(40) & 67 & $\dsb{83,66,6}_4$ & 5--8 & L(66) & 93 & $\dsb{96,79,6}_4$ & 5--8 & L(92)\\
      42 & $\dsb{70,54,6}_4$ & 5--8 & T & 68 & $\dsb{83,67,6}_4$ & 5--7 & T & 94 & $\dsb{96,80,6}_4$ & 5--7 & T\\
      43 & $\dsb{71,54,6}_4$ & 5--8 & L(42) & 69 & $\dsb{84,67,6}_4$ & 5--8 & L(68) & 95 & $\dsb{97,80,6}_4$ & 5--8 & L(94)\\
      44 & $\dsb{71,55,6}_4$ & 5--8 & T & 70 & $\dsb{84,68,6}_4$ & 5--7 & T & 96 & $\dsb{97,81,6}_4$ & 5--7 & T\\
      45 & $\dsb{72,55,6}_4$ & 5--8 & L(44) & 71 & $\dsb{85,68,6}_4$ & 5--8 & L(70) & 97 & $\dsb{98,81,6}_4$ & 5--8 & L(96)\\
      46 & $\dsb{72,56,6}_4$ & 5--8 & T & 72 & $\dsb{85,69,6}_4$ & 5--7 & T & 98 & $\dsb{98,82,6}_4$ & 5--7 & T\\
      47 & $\dsb{73,56,6}_4$ & 5--8 & L(46) & 73 & $\dsb{86,69,6}_4$ & 5--8 & L(72) & 99 & $\dsb{99,82,6}_4$ & 5--8 & L(98)\\
      48 & $\dsb{73,57,6}_4$ & 5--8 & T & 74 & $\dsb{86,70,6}_4$ & 5--7 & T & 100 & $\dsb{99,83,6}_4$ & 5--7 & T\\
      49 & $\dsb{74,57,6}_4$ & 5--8 & L(48) & 75 & $\dsb{87,70,6}_4$ & 5--8 & L(74) & 101 & $\dsb{100,83,6}_4$ & 5--8 & L(100)\\
      50 & $\dsb{74,58,6}_4$ & 5--8 & T & 76 & $\dsb{87,71,6}_4$ & 5--7 & T & 102 & $\dsb{100,84,6}_4$ & 5--7 & T\\
      51 & $\dsb{75,58,6}_4$ & 5--8 & L(50) & 77 & $\dsb{88,71,6}_4$ & 5--8 & L(76) &  & & & \\
      52 & $\dsb{75,59,6}_4$ & 5--8 & T & 78 & $\dsb{88,72,6}_4$ & 5--7 & T &  & & & \\
      \bottomrule
      \end{tabular}%
    }%
  \par\smallskip\noindent\parbox{\textwidth}{\footnotesize \emph{Note:} 
  In this table, ``T'' denotes Theorem~\ref{thm:main} with $m=1$ and 
  ``L$(i)$'' denotes Lemma~\ref{lem:lengthen} applied to stabilizer code No.~$i$ with $a$ equal to the difference of the lengths.}
\end{table}

\begin{itemize}
  \item After the release and latest update of~\cite{GrasslQuantum},
various sporadic constructions have improved several entries of~\cite{GrasslQuantum},
see, e.g., constructions from group codes~\cite{BP27},
skew cyclic codes~\cite{DAES27},
quasi-twisted codes \cite{EGLLO25}, 
homothetic-BCH codes~\cite{GHM26},
puncturing~\cite{GCGPW25}, 
Construction~X4~\cite{LWXZ26},
Hermitian hulls of cyclic codes and their extended codes~\cite{LYLFG26}, 
quasi-cyclic additive codes~\cite{LXYF26},
and the references therein. 
As we checked carefully, none of the quantum codes stated explicitly in these works
improves any entry of Table~\ref{tab:records}. 
In fact, the only stabilizer codes improving~\cite{GrasslQuantum} from Theorem~\ref{thm:main}
and Lemma~\ref{lem:lengthen} that also appear in these works
are the three ternary stabilizer codes with parameters 
$\dsb{80,63,6}_3$, $\dsb{80,64,6}_3$, and $\dsb{81,64,6}_3$ in~\cite{LYLFG26}. 
Due to the repetition of the parameters, 
we do not count them as improved stabilizer codes
and do not include them in Table~\ref{tab:records}. 
As a result, all the $102$ improved stabilizer codes in Table~\ref{tab:records} are new.

\item  Table~\ref{tab:records} lists the resulting $102$ improved stabilizer codes
for $q\in\{3,4\}$, namely $26$ for $q=3$ and $76$ for $q=4$.
Specifically, $49$ of them come directly from Theorem~\ref{thm:main} with $m=1$,
while $53$ are obtained by lengthening via Lemma~\ref{lem:lengthen}.
Among them, $\dsb{79,63,6}_3$ and $\dsb{81,65,6}_3$
attain the upper bound $6$ in~\cite{GrasslQuantum}. 
In addition, $\dsb{81,65,6}_3$ is distance-optimal among all 
$3$-ary quantum codes by Corollary~\ref{cor:optimal},
while for $q=4$ condition~\eqref{eq:opt-cond} requires $n\geq 198$
beyond the range $n\leq 100$ of Table~\ref{tab:records}. 
Moreover, all the parity-check matrices defined as in Definition~\ref{def:check-matrix} 
for the $49$ improved pure stabilizer codes directly derived from Theorem~\ref{thm:main} 
in Table~\ref{tab:records} are available at~\url{https://github.com/yanglimath/improved-quantum-stabilizer-codes}. 
\end{itemize}

\section{Conclusion}\label{sec:concl}

In this paper, we constructed $(7m+1)\times|X|$ parity-check matrices $\bH_m(X,\bgamma)$
over $\F_{q^2}$ from the constant polynomial $1$
and traces of seven nonconstant bivariate polynomials
over $\F_{q^{2m}}$ against an $\F_{q^2}$-basis of $\F_{q^{2m}}$.
For $|X|\geq 5$,
every five columns of $\bH_m(X,\bgamma)$ are linearly independent by Lemma~\ref{lem:five-indep}.
By Theorem~\ref{thm:lift}, suitable sets $X_\Omega$ and vectors $\bgamma$ yield parity-check
matrices of rank $7m+1$ whose row spaces are Hermitian self-orthogonal
linear codes of minimum distance at least $8q^{4(m-1)}$, 
and hence give pure stabilizer codes of minimum distance $6$.
Combining this framework with explicit $\F_q$-valued functions on $\F_{q^2}^2$,
we obtained in Theorem~\ref{thm:main} pure $\dsb{nq^{4(m-1)},nq^{4(m-1)}-14m-2,6}_q$ stabilizer codes
for every prime power $q\geq 3$, for every $n\in\cI_q$ when $m=1$,
and for every integer $24\leq n\leq q^4$ when $m\geq 2$.
When $m=1$, we further showed
in Corollary~\ref{cor:optimal} via the quantum linear programming bound
that the resulting $\dsb{n,n-16,6}_q$ stabilizer codes are distance-optimal
among all $q$-ary quantum codes whenever~\eqref{eq:opt-cond} holds,
in particular at length $q^4$ for all prime powers $q\geq 3$. 
By comparison, our stabilizer codes cover more flexible lengths
and achieve larger dimensions at length $q^{4m}$
than the known explicit families compared in Section~\ref{sec:tables}.
For $q\in\{3,4\}$ and $m=1$, our stabilizer codes 
from Theorem~\ref{thm:main} together with those derived from them by lengthening
directly give the $102$ improved stabilizer codes 
in Table~\ref{tab:records} compared with Grassl's tables~\cite{GrasslQuantum}.

\section*{Acknowledgment}

This work was supported by the Nanyang Technological University under Research Grant 04INS000047C230 and 
jointly supported by Nanyang Technological University and VinUniversity under 
Research Grant 03INS002408C230. 
Claude Opus 5.5 (Anthropic) was used to assist
with the language polishing and computational verification of examples.
The authors take full responsibility for all statements, proofs,
and claims of originality.



\begin{thebibliography}{99}
\small\setlength{\itemsep}{2pt}

\bibitem{Aly}
S.~A. Aly, A.~Klappenecker, and P.~K. Sarvepalli, ``On quantum and classical BCH codes,'' \emph{IEEE Trans. Inf. Theory}, vol.~53, no.~3, pp.~1183--1188, 2007.

\bibitem{AK}
A.~Ashikhmin and E.~Knill, ``Nonbinary quantum stabilizer codes,'' \emph{IEEE Trans. Inf. Theory}, vol.~47, no.~7, pp.~3065--3072, 2001.

\bibitem{BP27}
T.~Bag and D.~Panario, ``Quantum codes from group codes,'' \emph{Cryptogr. Commun.}, vol.~19, no.~1, Art. no.~5, 2027.

\bibitem{BB07}
S.~S. Bullock and G.~K. Brennen, ``Qudit surface codes and gauge theory with finite cyclic groups,'' \emph{J. Phys. A, Math. Theor.}, vol.~40, no.~13, pp.~3481--3505, 2007.

\bibitem{CLX05}
H.~Chen, S.~Ling, and C.~Xing, ``Quantum codes from concatenated algebraic-geometric codes,'' \emph{IEEE Trans. Inf. Theory}, vol.~51, no.~8, pp.~2915--2920, 2005.

\bibitem{Couvreur}
A.~Couvreur, ``The dual minimum distance of arbitrary-dimensional algebraic-geometric codes,'' \emph{J. Algebra}, vol.~350, no.~1, pp.~84--107, 2012.

\bibitem{DAES27}
A.~Delhoum, N.~Aydin, M.~F. Ezerman, and P.~Seneviratne, ``New qubit and qutrit stabilizer codes from Hermitian dual-containing skew codes,'' \emph{Finite Fields Appl.}, vol.~118, Art. no.~102906, 2027.

\bibitem{Dumer1995}
I.~Dumer, ``Nonbinary double-error-correcting codes designed by means of algebraic varieties,'' \emph{IEEE Trans. Inf. Theory}, vol.~41, no.~6, pp.~1657--1666, 1995.

\bibitem{EGLLO25}
M.~F. Ezerman, M.~Grassl, S.~Ling, F.~\"Ozbudak, and B.~\"Ozkaya, ``Characterization of nearly self-orthogonal quasi-twisted codes and related quantum codes,'' \emph{IEEE Trans. Inf. Theory}, vol.~71, no.~1, pp.~499--517, 2025.

\bibitem{GHM26}
C.~Galindo, F.~Hernando, and H.~Mart\'{\i}n-Cruz, ``New quantum codes from homothetic-BCH codes,'' \emph{Comput. Appl. Math.}, vol.~45, no.~4, Art. no.~132, 2026.

\bibitem{GHR19}
C.~Galindo, F.~Hernando, and D.~Ruano, ``Classical and quantum evaluation codes at the trace roots,'' \emph{IEEE Trans. Inf. Theory}, vol.~65, no.~4, pp.~2593--2602, 2019.

\bibitem{GrasslProp}
M.~Grassl, ``Algebraic quantum codes: Linking quantum mechanics and discrete mathematics,'' \emph{Int. J. Comput. Math., Comput. Syst. Theory}, vol.~6, no.~4, pp.~243--259, 2021.

\bibitem{GrasslQuantum}
M.~Grassl, \emph{Bounds on the Minimum Distance of Quantum Codes}. Last updated May 2024. Accessed: Dec. 2026. [Online]. Available: \url{https://www.codetables.de/QECC/}

\bibitem{GR2015}
M.~Grassl and M.~R\"otteler, ``Quantum MDS codes over small fields,'' in \emph{Proc. IEEE Int. Symp. Inf. Theory (ISIT)}, Hong Kong, China, 2015, pp.~1104--1108.

\bibitem{GCGPW25}
J.~S. Gundersen, R.~B. Christensen, M.~Grassl, P.~Popovski, and R.~Wisniewski, ``Puncturing quantum stabilizer codes,'' \emph{IEEE J. Sel. Areas Inf. Theory}, vol.~6, pp.~74--84, 2025.

\bibitem{JX12}
L.~Jin and C.~Xing, ``Euclidean and Hermitian self-orthogonal algebraic geometry codes and their application to quantum codes,'' \emph{IEEE Trans. Inf. Theory}, vol.~58, no.~8, pp.~5484--5489, 2012.

\bibitem{Ketkar}
A.~Ketkar, A.~Klappenecker, S.~Kumar, and P.~K. Sarvepalli, ``Nonbinary stabilizer codes over finite fields,'' \emph{IEEE Trans. Inf. Theory}, vol.~52, no.~11, pp.~4892--4914, 2006.

\bibitem{LaGuardia14}
G.~G. La~Guardia, ``On the construction of nonbinary quantum BCH codes,'' \emph{IEEE Trans. Inf. Theory}, vol.~60, no.~3, pp.~1528--1535, 2014.

\bibitem{LWKL25}
P.~Li, Y.~Wei, X.~Kai, and J.~Li, ``Some new quantum codes from constacyclic BCH codes,'' \emph{Int. J. Theor. Phys.}, vol.~64, no.~2, Art. no.~27, 2025.

\bibitem{LX2010}
Z.~Li and L.~Xing, ``On a problem concerning the quantum Hamming bound for impure quantum codes,'' \emph{IEEE Trans. Inf. Theory}, vol.~56, no.~9, pp.~4731--4734, 2010.

\bibitem{LN1997}
R.~Lidl and H.~Niederreiter, \emph{Finite Fields}, 2nd~ed. Cambridge, U.K.: Cambridge Univ. Press, 1997.

\bibitem{LWXZ26}
Q.~Liu, X.~Wu, H.~Xu, and H.~Zhou, ``Construction X4 for quantum stabilizer codes,'' \emph{IEEE Trans. Inf. Theory}, vol.~72, no.~11, pp.~8357--8373, 2026.

\bibitem{LXYF26}
L.~Lu, R.~Xu, R.~Yang, and Q.~Fu, ``Ancestor lifting of quasi-cyclic additive codes and certified quantum codes,'' 2026, arXiv:2610.36700.

\bibitem{LYLFG26}
L.~Lu, R.~Yang, Y.~Liu, Q.~Fu, and G.~Guo, ``Hermitian hulls of cyclic codes and exact dual distances of extended linear codes,'' 2026, arXiv:2607.12242.

\bibitem{Rains}
E.~M. Rains, ``Nonbinary quantum codes,'' \emph{IEEE Trans. Inf. Theory}, vol.~45, no.~6, pp.~1827--1832, 1999.

\bibitem{SK2005}
P.~K. Sarvepalli and A.~Klappenecker, ``Nonbinary quantum Reed-Muller codes,'' in \emph{Proc. IEEE Int. Symp. Inf. Theory (ISIT)}, Adelaide, SA, Australia, 2005, pp.~1023--1027.

\bibitem{TZ14}
J.-P. Tillich and G.~Z\'emor, ``Quantum LDPC codes with positive rate and minimum distance proportional to the square root of the blocklength,'' \emph{IEEE Trans. Inf. Theory}, vol.~60, no.~2, pp.~1193--1202, 2014.

\bibitem{WZ26}
X.~Wang and J.~Zhou, ``Hermitian dual-containing constacyclic BCH codes of new length and related quantum codes,'' \emph{Quantum Inf. Process.}, vol.~25, no.~3, Art. no.~94, 2026.

\bibitem{ZLWY21}
X.~Zhao, X.~Li, Q.~Wang, and T.~Yan, ``A family of Hermitian dual-containing constacyclic codes and related quantum codes,'' \emph{Quantum Inf. Process.}, vol.~20, no.~5, Art. no.~186, 2021.

\end{thebibliography}
\end{document}